\documentclass[pdflatex,sn-mathphys-num]{sn-jnl}

\usepackage{graphicx}%
\usepackage{multirow}%
\usepackage{amsmath,amssymb,amsfonts}%
\usepackage{amsthm}%
\usepackage{mathrsfs}%
\usepackage[title]{appendix}%
\usepackage{xcolor}%
\usepackage{textcomp}%
\usepackage{manyfoot}%
\usepackage{booktabs}%
\usepackage{algorithm}%
\usepackage{algorithmicx}%
\usepackage{algpseudocode}%
\usepackage{listings}%
\usepackage{pgfplots,pgfplotstable}
\usetikzlibrary{plotmarks}
\pgfplotsset{compat=1.18}

\usepackage{amsmath,amssymb,booktabs,listings,tikz}
\usetikzlibrary{arrows.meta}

\newcommand{\Cn}{\operatorname{Cn}}
\newcommand{\out}{\operatorname{out}}

\newcommand{\MF}{\operatorname{MaxFam}}
\newcommand{\isa}[1]{\texttt{\detokenize{#1}}}
\newcommand{\atpsystem}[1]{\textsf{{#1}}}
\newcommand{\rio}{{\atpsystem{rio}}}
\newcommand{\icp}{{\atpsystem{IOCondProver}}}
\newcommand{\extr}{{\atpsystem{IsaIOL}}}
\newcommand{\isasat}{{\atpsystem{IsaSAT}}}

\theoremstyle{thmstyleone}%
\newtheorem*{extlemma}{Lemma}% 

\hypersetup{bookmarksdepth=2,pdftitle={Verified Automation of Input/Output Logics with Constraints and Norm Preferences},pdfauthor={Alexander Steen},pdfauthor={Alexander Steen}}

\begin{document}

\title[Verified Automation of I/O Logics]{Verified Automation of Input/Output Logics with Constraints and Norm Preferences}

\author*[1]{\fnm{Alexander} \sur{Steen}}\email{alexander.steen@uni-greifswald.de}

\affil*[1]{\orgdiv{Institute of Mathematics and Computer Science}, \orgname{University of Greifswald}, \orgaddress{\city{Greifswald}, \country{Germany}}}

%%%%%%%%%%%%%%%%%%%%%%%%%%%%%%%%%%%%%%%%%%%%%%%%%%%%%%%%%%%%%%%%%%%%%%%%%%%%%%%%%%%%%%%%%%%%%%%%%
\abstract{For a given set of conditional norms and a factual input, the
output problem of Input/Output (I/O) logic asks for a finite representation
of all entailed obligations. This article presents an Isabelle/HOL
formalization of the four principal propositional I/O operators and their
throughput variants. For constrained and preferred
output, the formalization verifies the selection of alternatives and the
construction of a basis for each. The formalization revealed issues in the
reconstruction of weakly triggered norm sets, the enumeration of maximal
feasible sets and the aggregation of output bases, and guided corrections
to the \rio\ prover. A verified executable refinement is extracted as a
stand-alone reasoning system, \extr. The article also presents a reusable,
prover-independent benchmark collection comprising 1,836 problems with
18,948 conjecture occurrences across five families. A comparative evaluation
of \extr, \rio\ and \icp\ on these benchmarks shows that the extracted
engine is competitive on several benchmark families.}


\maketitle
%%%%%%%%%%%%%%%%%%%%%%%%%%%%%%%%%%%%%%%%%%%%%%%%%%%%%%%%%%%%%%%%%%%%%%%%%%%%%%%%%%%%%%%%%%%%%%%%%

%%%%%%%%%%%%%%%%%%%%%%%%%%%%%%%%%%%%%%%%%%%%%%%%%%%%%%%%%%%%%%%%%%%%%%%%%%%%%%%%%%%%%%%%%%%%%%%%%
%%%%%%%%%%%%%%%%%%%%%%%%%%%%%%%%%%%%%%%%%%%%%%%%%%%%%%%%%%%%%%%%%%%%%%%%%%%%%%%%%%%%%%%%%%%%%%%%%
%%%%%%%%%%%%%%%%%%%%%%%%%%%%%%%%%%%%%%%%%%%%%%%%%%%%%%%%%%%%%%%%%%%%%%%%%%%%%%%%%%%%%%%%%%%%%%%%%
\section{Introduction}\label{sec:intro}
Normative reasoning studies reasoning patterns and systems for deriving obligations, permissions and prohibitions with respect to a given set of norms and a description of the current situation in which they are applied~\cite{handbookDeonNorm}.
In automated normative reasoning, a reasoning system infers such entailed normative statements automatically. The inferred normative output depends on how the applicable norms interact, in particular when they impose conflicting obligations or when some norms take precedence over others. Automated normative reasoning has topical applications in artificial intelligence research: it provides formal methods for assessing compliance~\cite{compliance}, supporting human decisions~\cite{medethex}, or selecting actions under normative constraints~\cite{shamsPlans}. 

Input/Output (I/O) logic~\cite{mvt} provides one specific family of such normative reasoning systems.
I/O logic represents a conditional norm as a pair $(a,x)$, where $a$ gives the condition under
which the norm applies and $x$ gives its normative output. Both $a$ and $x$ are expressions of a logical language
(here, propositional logic). The norms themselves do not carry any truth value. Input $A$ is a set
of formulas that describe the current factual state in which the norms are being applied. An
output operator $\out(N,A)$ then infers applicable obligations from a set of conditional norms $N$ and input $A$.
The four principal output operations of I/O logic, $\out_i$, $i \in \{1,2,3,4\}$, differ along two dimensions: whether reasoning by cases is available and whether a derived output may serve as input to a further norm. 
Constrained I/O logics furthermore support handling norm conflicts by aggregating
maximal norm sets with consistent output~\cite{mvtc}. Also, additional preferences may be imposed
on the norms~\cite{parent}.

Given an input $A$, a set of conditional norms $N$, and a formula $\varphi$, the \emph{entailment problem}
of I/O logic asks whether $\varphi \in \out(N,A)$, i.e., whether the obligation represented by $\varphi$
is in force.
The \emph{output problem}~\cite{steenSAT}, in contrast, asks for a finite representation of $\out(N,A)$ as a whole
suitable for answering any number of such questions by classical consequence checks, or for
inspection of the current obligation space. 
Whereas most of the established research results focus on the former problem
(see related work below), the author's previous work on reductions to SAT 
and the corresponding reasoner \rio\ address the latter problem~\cite{steenSAT}. 
The output problem is motivated by scenarios where the set of consequences is itself
the object of further reasoning. An entailment procedure can decide each individual candidate 
output, but a sequence of such queries does not, in general, establish a characterization of the
entire output set.
Moreover, a finite representation of the entire output makes it possible to compare two
normative systems on a given input, or to check whether removing a norm changes
that output~\cite{BoellaPigozziVanDerTorre2009}.
For constrained and preferred output, one may also need to identify the underlying
family of maximal norm sets themselves, which even complete knowledge of
aggregate output membership does not determine in general.

The output problem, definitions of finite bases for unconstrained, constrained and preferred output,
their construction via SAT reduction, and the implementation in the \rio\ reasoning system were introduced
in the author's previous work~\cite{steenSAT}. 
In this article, a formalization of \rio's underlying finite basis construction approach in
Isabelle/HOL~\cite{nipkow2002isabelle} is presented. In particular, the contributions are:
\begin{itemize}
\item The four output operators, including their throughput variants, are formalized. It is formally verified that their finite bases answer every membership test (Sect.~\ref{sec:bases}), and that constrained and preferred I/O reasoning based on these
bases is correct (Sect.~\ref{ssec:constrained}). The formalization uncovered fixable issues in the published SAT reduction and led to several bug fixes in the \rio\ codebase (Sect.~\ref{sec:corrections}).
\item A refinement of the relevant Isabelle/HOL theories to executable Standard ML (SML) is given, denoted \extr. It uses a naive verified reference SAT procedure or, optionally, connects to IsaSAT~\cite{isasat} for SAT reasoning (Sect.~\ref{sec:refine}).
\item A reusable and prover-independent benchmark suite consisting of five different benchmark families is presented. It covers unconstrained, constrained and preferred output (Sect.~\ref{sec:bench}).
\item \extr\ is evaluated on that benchmark suite for success rate and runtime performance, and compared to 
 the existing reasoning systems \rio\ and \icp\ (Sect.~\ref{sec:eval}), demonstrating that it provides a competitive reference implementation.
\end{itemize}
 To the author's knowledge, the presented benchmark suite is the first prover-independent collection of reasoning problems designed for systematic correctness and performance testing across unconstrained, constrained and preferred propositional I/O logic reasoning.
 
The Isabelle/HOL theory files, benchmark suite, auxiliary evaluation scripts, and primary evaluation data are open source under the MIT License and are archived via Zenodo~\cite{artifactSoftware,artifactBenchmarks,artifactEvaluation,artifactMeasurements}.
Appendix~\ref{app:data} provides details on the structure of the software artifacts and primary measurement data. Appendices~\ref{app:evaluation} and \ref{app:engine} provide instructions on reproducing the evaluation results and running \extr, respectively.

\paragraph{Related work.}
There already exists substantial work on I/O logic in Isabelle/HOL.
Benzmüller et al. represent basic output ($\out_2$) and basic reusable output ($\out_4$) via modal semantics and give a faithful embedding in HOL~\cite{iohol}. The formalization allows reasoning about a restricted set of normative systems from within Isabelle/HOL. Farjami's algebraic treatment includes preferences and uncertainty~\cite{farjami}. Farjami and Pasetto formalize all four constrained operators in Isabelle/HOL, including maximal feasible families and their credulous and skeptical outputs~\cite{farjamiPasetto}. This article, instead, verifies the construction of finite bases for unconstrained and constrained I/O reasoning, including preference selections, and exports a stand-alone reasoner implementation.

Makinson and van der Torre already reduce basic and basic reusable entailment to classical entailment by relabelling \cite{mvt}. Sun and Robaldo give a complexity analysis and oracle algorithms for I/O decision problems, including constrained entailment \cite{sun}.
Previous work of the author on goal-directed algorithms employs classical consequence tests \cite{goal}. Lellmann gives sequent calculi by relating I/O entailment to conditional logics, and implements \icp\ based on these calculi in Prolog \cite{lellmann}. Ciabattoni and Rozplokhas give proof-search calculi for causal I/O logics, relate them to the original output operations and derive complexity bounds \cite{cr}, but an implementation or empirical evaluation of the calculus is not reported. Piazza and Sabatini~\cite{piazzaSabatini2026} give hypersequent calculi for credulous reasoning in constrained I/O logics. Van Berkel and Sabatini~\cite{vanBerkelSabatini2026} employ terminating decomposition trees for credulous reasoning with maximal consistent sets of norms in the context of logical argumentation.
All of these works address the entailment problem rather than the output problem.

Parent and van der Torre collect a set of reasoning examples of detachment, including contrary-to-duty and priority cases. The motivation is to compare normative inference patterns \cite{detachment} rather than to provide benchmarks for assessing the reasoning performance of implemented systems. Nevertheless, they can be used as valuable regression tests for reasoning systems. LogiKEy provides encoded Isabelle/HOL case studies in basic output $\out_2$ \cite{logikeydata}. DAPRECO contributes a knowledge base of the EU's General Data Protection Regulation (GDPR) provisions in reified I/O logic \cite{dapreco}. It is not readily applicable as a benchmark suite as it does not provide potential output queries and their validity status under different output semantics.

Earlier comparative empirical experiments in normative reasoning include Robaldo et al.'s evaluation of compliance checkers on synthetic data for a shared legal use case \cite{compliance}. Those experiments compare implementations of compliance rules in several languages.
For I/O logic reasoning, there seems to be no related work on structured, reusable and prover-independent benchmark sets. Lellmann discusses the need for performance evaluations in the context of \icp, but defers an evaluation for lack of suitable I/O logic benchmarks \cite[Sect.~4]{lellmann}.

%%%%%%%%%%%%%%%%%%%%%%%%%%%%%%%%%%%%%%%%%%%%%%%%%%%%%%%%%%%%%%%%%%%%%%%%%%%%%%%%%%%%%%%%%%%%%%%%%
%%%%%%%%%%%%%%%%%%%%%%%%%%%%%%%%%%%%%%%%%%%%%%%%%%%%%%%%%%%%%%%%%%%%%%%%%%%%%%%%%%%%%%%%%%%%%%%%%
%%%%%%%%%%%%%%%%%%%%%%%%%%%%%%%%%%%%%%%%%%%%%%%%%%%%%%%%%%%%%%%%%%%%%%%%%%%%%%%%%%%%%%%%%%%%%%%%%
\section{Preliminaries}\label{sec:pre}
Let $L$ be a classical propositional language with entailment relation $\vdash$,
$A\subseteq L$ an input, and $N\subseteq L\times L$ a normative system (i.e., a set of conditional norms). The norm $(a,x)$ reads as \emph{``$x$ is obligatory under condition $a$''}, where $x$ is called the \emph{head} and $a$ is the \emph{body} of the norm. Norms themselves have no truth value. Write $N(X)=\{x \in L \mid \exists a\in X.\ (a,x)\in N\}$ and let $\Cn(S) := \{ x \in L \mid S \vdash x\}$ denote classical consequence closure. A complete extension of a set $A \subseteq L$ is a maximal consistent theory extending $A$ or the inconsistent theory $L$. Write $\mathcal V_A$ for the complete extensions of $A$. The unconstrained output operations~\cite{mvt} are:
\[
\begin{aligned}
\out_1(N,A)&=\Cn\big(N(\Cn(A))\big),\\
\out_2(N,A)&=\bigcap_{V\in\mathcal V_A}\Cn(N(V)),\\
\out_3(N,A)&=\bigcap\big\{\Cn(N(B))\mid A\subseteq B=\Cn(B),\ N(B)\subseteq B\big\},\\
\out_4(N,A)&=\bigcap\big\{\Cn(N(V))\mid V\in\mathcal V_A,\ N(V)\subseteq V\big\}.
\end{aligned}
\]
The operators are referred to as \emph{simple-minded}, \emph{basic}, \emph{reusable} and \emph{basic reusable}
output, respectively. 
Basic output $\out_2$ reasons by cases over complete extensions, and reusable output $\out_3$ permits detached heads to trigger further norms. $\out_4$ combines both features. Throughput, written $\out_i^+$, adds all identity norms $(a,a)$ before applying the operation. For example, with input $A = \{a\lor b\}$ and norms $N = \big\{(a,x),(b,x),(x,y)\big\}$, it holds that $x \in \out_2(N,A)$, $\{x,y\} \subseteq \out_4(N,A)$ and $\{x,y\} \cap \out_1(N,A) = \emptyset$.
\medskip

\textit{Proof theory~\cite{mvt}.} For input $A$, norm set $N$, and conjectured output $x \in L$, I/O logic proof theory closes the set of pairs $N \cup \{(\top,\top)\}$ under replacement of equivalents and the following rules:
\begin{align*}
\mathrm{SI}:&\quad (a,x),\ b\vdash a \ \Longrightarrow\ (b,x)
&\mathrm{WO}:&\quad (a,x),\ x\vdash y\ \Longrightarrow\ (a,y)\\
\mathrm{AND}:&\quad (a,x),(a,y)\ \Longrightarrow\ (a,x\land y)
&\mathrm{OR}:&\quad (a,x),(b,x)\ \Longrightarrow\ (a\lor b,x)\\
\mathrm{CT}:&\quad (a,x),(a\land x,y)\ \Longrightarrow\ (a,y).
\end{align*}
Here the empty conjunction is defined as $\top$. 

All four systems use strengthening of input (SI), weakening of output (WO) and conjunction of outputs (AND). Basic output adds OR, reusable output adds cumulative transitivity (CT), and basic reusable output adds both. Throughput adds the pair $(a,a)$ for every $a \in L$~\cite{mvtc}. Output $x$ is derivable from (finite) input $A$ iff $(\bigwedge A, x)$ is 
contained in the least closure of the above set using the appropriate rules.
Note that this proof theory characterizes derivability in I/O logic, but its inference rules do not by themselves yield a terminating proof-search procedure. 

Constrained output fixes a set of constraints $C \subseteq L$. $M\subseteq N$ is called feasible when $C \cup \out_i(M,A)$ is consistent. Write $\MF(N,A,C)$ for the family of inclusion-maximal feasible subsets, with the operator and throughput setting clear from the context. Credulous output is the union of the theories $\out_i(M,A)$ over this family, and skeptical output is their intersection \cite{mvtc}. For preferred output, instead of taking all elements of $\MF(N,A,C)$,
a selection of those with respect to a preference relation $\succ$ can be employed~\cite{DBLP:journals/japll/BoellaT08,parent}.

%%%%%%%%%%%%%%%%%%%%%%%%%%%%%%%%%%%%%%%%%%%%%%%%%%%%%%%%%%%%%%%%%%%%%%%%%%%%%%%%%%%%%%%%%%%%%%%%%
%%%%%%%%%%%%%%%%%%%%%%%%%%%%%%%%%%%%%%%%%%%%%%%%%%%%%%%%%%%%%%%%%%%%%%%%%%%%%%%%%%%%%%%%%%%%%%%%%
%%%%%%%%%%%%%%%%%%%%%%%%%%%%%%%%%%%%%%%%%%%%%%%%%%%%%%%%%%%%%%%%%%%%%%%%%%%%%%%%%%%%%%%%%%%%%%%%%
\section{Formalization in Isabelle/HOL}

%%%%%%%%%%%%%%%%%%%%%%%%%%%%%%%%%%%%%%%%%%%%%%%%%%%%%%%%%%%%%%%%%%%%%%%%%%%%%%%%%%%%%%%%%%%%%%%%%
  \subsection{Overall Architecture}\label{ssec:architecture}
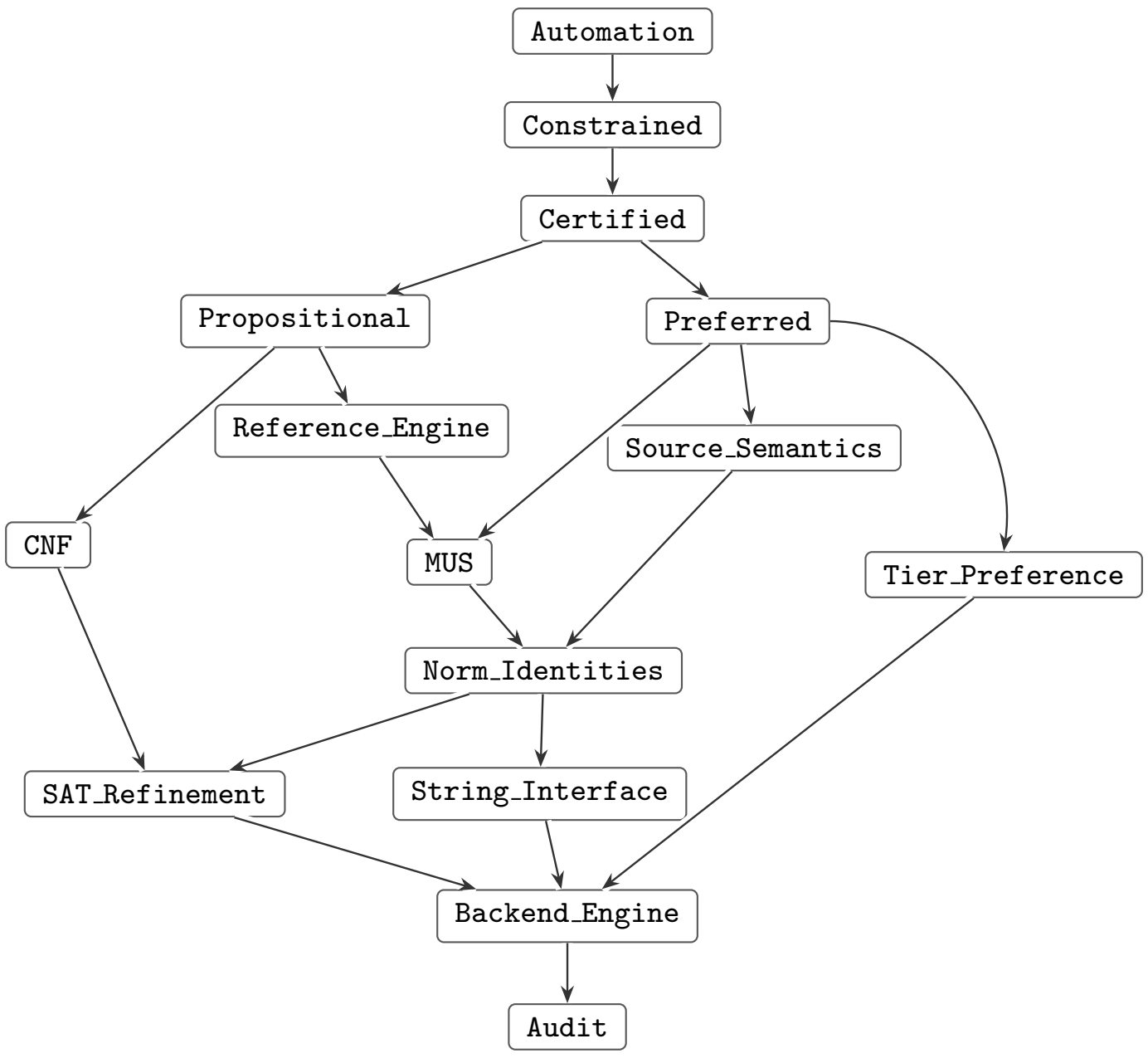
\begin{figure}[tb]
  \centering
  \begin{tikzpicture}[x=1cm,y=0.91cm,
   theory/.style={draw=black!65,rounded corners=1.5pt,fill=white,inner xsep=4pt,inner ysep=3pt,font=\footnotesize\ttfamily},
   dep/.style={-{Stealth[length=4pt]},line width=.45pt,draw=black!80,preaction={draw=white,line width=2.5pt,-}}]
  \node[theory] (Automation) at (0,0) {Automation};
  \node[theory] (Constrained) at (0,-.82) {Constrained};
  \node[theory] (Certified) at (0,-1.64) {Certified};
  \node[theory] (Propositional) at (-2.45,-2.54) {Propositional};
  \node[theory] (Preferred) at (1,-2.54) {Preferred};
  \node[theory] (CNF) at (-4.5,-4.5) {CNF};
  \node[theory] (Reference_Engine) at (-2,-3.5) {Reference\_Engine};
  \node[theory] (Source_Semantics) at (1.13,-3.65) {Source\_Semantics};
  \node[theory] (MUS) at (-1.3,-4.65) {MUS};
  \node[theory] (Tier_Preference) at (3.12,-4.76) {Tier\_Preference};
  \node[theory] (Norm_Identities) at (-.55,-5.6) {Norm\_Identities};
  \node[theory] (SAT_Refinement) at (-3.65,-6.68) {SAT\_Refinement};
  \node[theory] (String_Interface) at (-.58,-6.68) {String\_Interface};
  \node[theory] (Backend_Engine) at (-.36,-7.75) {Backend\_Engine};
  \node[theory] (Audit) at (-.36,-8.72) {Audit};
  \draw[dep] (Automation) -- (Constrained);
  \draw[dep] (Constrained) -- (Certified);
  \draw[dep] (Certified) -- (Preferred);
  \draw[dep] (Certified) -- (Propositional);
  \draw[dep] (Propositional) -- (Reference_Engine);
  \draw[dep] (Propositional) -- (CNF);
  \draw[dep] (Preferred) -- (Source_Semantics);
  \draw[dep] (Preferred) -- (MUS);
  \draw[dep] (Preferred.east) to[out=0,in=82] (Tier_Preference.north);
  \draw[dep] (Reference_Engine) -- (MUS);
  \draw[dep] (MUS) -- (Norm_Identities);
  \draw[dep] (Source_Semantics) -- (Norm_Identities);
  \draw[dep] (CNF) -- (SAT_Refinement);
  \draw[dep] (Norm_Identities) -- (SAT_Refinement);
  \draw[dep] (Norm_Identities) -- (String_Interface);
  \draw[dep] (Tier_Preference) -- (Backend_Engine);
  \draw[dep] (SAT_Refinement) -- (Backend_Engine);
  \draw[dep] (String_Interface) -- (Backend_Engine);
  \draw[dep] (Backend_Engine) -- (Audit);
  \end{tikzpicture}
  \caption{Direct imports among the theories of \isa{IO_Automation}. An arrow points from an imported theory to its user. The common \isa{IO_} prefix of each theory is omitted.}\label{fig:imports}
  \end{figure}

  The \isa{IO_Automation} session contains approx. 3,200 lines (excluding comments, blank lines, etc.)
  of formal source across 15 theory files. Figure~\ref{fig:imports} shows their direct import
  structure. The theory files can be grouped by primary purpose as follows:
  \begin{description}\itemsep1em
    \item[Output, selection and preferences.]
    \isa{Automation} defines the four output operators and proves their basis and throughput theorems. \isa{Constrained} proves maximal selection and the corresponding membership tests. \isa{Certified} packages the operators behind a common interface and states the abstract SAT contract as an Isabelle locale. \isa{Preferred} treats selection and aggregation on output families. \isa{Source_Semantics} proves basic properties of named norms (used for extracting bases), while \isa{Tier_Preference} proves a specific Brass-style lifting of norm preferences~\cite{parent,brass} used as a concrete comparison on norm sets.
    
    \item[Finite representations and refinements.]
    \isa{Propositional} introduces syntax and finite support, and defines and verifies the truth-table decision procedure used by later theories. \isa{Reference_Engine} refines the operators to computations on lists. \isa{MUS} verifies and refines the reconstruction of weakly triggered sets from minimal unsatisfiable subsets (MUSes) and refines preference-based queries. \isa{Norm_Identities} verifies direct enumeration of maximal and preferred sets of named norms.
    
    \item[SAT solving and executable interfaces.]
    \isa{CNF} verifies the translation from propositional formulas to SAT instances, and falls back to truth-table enumeration
    in the case of inconclusive SAT solver answers. \isa{SAT_Refinement} proves that the I/O reasoning algorithms work with any correct SAT procedure. \isa{String_Interface} makes the engine callable from Standard ML with names supplied at runtime (i.e., without a fixed propositional vocabulary). \isa{Backend_Engine} exports the SML interface in which the caller supplies the satisfiability procedure.
  \end{description}
  
    The \isa{Audit} theory imports the executable engine and checks the proof dependencies of the central theorems.
  In particular, the build fails if any of the designated theorems depends on a skipped proof or an
  Isabelle proof oracle. 
  The formalization corpus also includes optional \isa{IsaSAT} sessions to connect the optimized \isasat\ solver
  to the CNF interface (Sect.~\ref{sec:refine}). Details are omitted here. The following subsections
  present the central results of the formalization.

  %%%%%%%%%%%%%%%%%%%%%%%%%%%%%%%%%%%%%%%%%%%%%%%%%%%%%%%%%%%%%%%%%%%%%%%%%%%%%%%%%%%%%%%%%%%%%%%%%
  \subsection{Global Design Decisions}\label{ssec:design}
  
  The formalization makes four design decisions that connect the semantics of I/O logic to the executable reasoning procedure:
  \begin{enumerate}
  \item Formulas are modelled as sets of worlds. Propositional syntax is introduced later for execution.
  \item Norm identifiers, as already used by \rio, are treated as an integral part of the norm itself, in
  particular for expressing preferences.
  \item SAT assumptions are bundled in an Isabelle locale so that the correctness proofs apply across different
  SAT solvers.
  \item Output bases are reused across different conjectured output queries.
  \end{enumerate}
  They are explained in more detail next.
  
  \paragraph{Semantic formulas and executable syntax.}
  For the modelling of the basic I/O operations, a formula is represented by a set of worlds of an arbitrary type.
  Thus $p\in\Cn(A)$ reduces to $\bigcap A\subseteq p$, and classically equivalent formulas are equal. This gives
  a syntax-independent way of proving the basis theorems for all four output operations using sets.
  For execution, \isa{Propositional} introduces a formula data type, and interprets worlds as
  valuations of their atoms. The function \isa{denote} maps each concrete syntax expression
  to the set of valuations satisfying it. The correspondence theorems for consequence and satisfiability carry the semantic results over to the syntax-based representation. Each finite problem only uses finitely many atoms, so the procedure can enumerate assignments even when the type of atom names is infinite.

  \paragraph{Norm pairs and identifiers.}
  The standard I/O operators from the literature use a set of pairs $(a,x)$.
  A prover input, however, may declare the same pair under two names, for instance when two
  regulatory authorities provide the same norm. A preference declaration in TPTP NXF syntax~\cite{nxf,steen2025tptpworldinfrastructurenonclassical} as used in
  \rio\ can assign those names different priorities for resolving conflicting norms. A reasoning system that reduces the normative system to distinct norms without preserving name labels can therefore change which norm families are preferred.
  In the formalization, a set of named norms is represented by a set $I$ of identifiers and a map $e$ assigning each identifier its norm pair $(a,x)$. For $M\subseteq I$ we define
  \[
    \out_i^{\mathrm{id}}(M,A) := \out_i(e[M],A),
    \qquad e[M]=\{e(i)\mid i\in M\},
  \]
  where $\out_i^{\mathrm{id}}$ is a lifted output operator on norm identifiers (instead of norms themselves).
  This projection gives the usual I/O operators their ordinary argument. Feasibility then depends only on $e[M]$, while priorities can refer to the individual members of $M$. If $M$ is maximal feasible, it contains every identifier in $I$ whose norm pair is in $e[M]$, since adding such an identifier preserves feasibility. This justifies searching over distinct norm pairs and recovering all their identifiers from the problem statement before applying preferences.

  \paragraph{A shared contract for SAT procedures.}
  The locale \isa{sat_oracle} fixes a Boolean function \isa{solve} and assumes that $\isa{solve}(F)$ holds exactly when the formulas in $F$ have a common model. Basis construction, constrained selection and query correctness are proved with respect to this contract, so these proofs apply to any procedure satisfying it. At the executable level, \isa{formula_sat_backend} states the corresponding contract for lists of concrete syntax formulas. The reference truth-table procedure satisfies it directly. The \isasat\ integration uses the verified CNF translation for bridging correctness.

  \paragraph{Computing alternatives before answering queries.}
  The formalization computes the maximal feasible family $\MF(N,A,C)$ and, where applicable, restricts it to the preferred alternatives. A finite output basis is prepared for each remaining alternative. This makes it possible to access the alternatives themselves. For fixed norms, input, constraints and priorities, the same bases serve all subsequent conjectures under the chosen output operation $\out_i$. A credulous query requires entailment by some selected basis, and a skeptical query requires entailment by every selected basis (see Sect.~\ref{ssec:constrained} below).

  %%%%%%%%%%%%%%%%%%%%%%%%%%%%%%%%%%%%%%%%%%%%%%%%%%%%%%%%%%%%%%%%%%%%%%%%%%%%%%%%%%%%%%%%%%%%%%%%%
  \subsection{Finite Bases}\label{sec:bases}
  \newcommand{\body}{\mathrm{body}}
  \newcommand{\head}{\mathrm{head}}
  For the definitions of the four output operators in the formalization, the predicates
  for complete extensions and consequence closure
  (cf.\ the definitions of $\out_i$ from Sect.~\ref{sec:pre}) are given as 
  abstract notions based on the semantical formula representation. In particular, they are independent of the procedures 
  that compute bases.

  Given a norm $n = (a,x)$, let $\body(n) = a$ and $\head(n) = x$ for the norm's body and head, respectively.
  For norm sets $N$ let $\body(N) := \{ \body(n) \mid n \in N\}$ and $\head(N) := \{ \head(n) \mid n \in N\}$,
  respectively.
  A non-empty $M\subseteq N$ is \emph{weakly triggered by $A$},
  written $A \blacktriangleright M$, if $A\vdash\bigvee_{n\in M} \body(n)$. If $M$ is moreover a minimal subset of norms (with respect to set inclusion) satisfying this property, it is called
  minimally weakly triggered, written $A \blacktriangleright\!\blacktriangleright M$.
  Let $m(N)=\{\neg a\lor x\mid(a,x)\in N\}$ denote the \emph{materialization} of $N$~\cite{mvt}.
  
  The finite basis of $\out_i(N,A)$ is denoted $B_i$. 
  For finite $N$ the formalization verifies the following four constructions from the SAT-based approach~\cite{steenSAT}:
  \begin{enumerate}
  \item $B_1$ is the set of the heads of all norms whose bodies are entailed by $A$.
  \item $B_2$ is the set containing $\bigvee_{n\in M}\head(n)$ for each weakly triggered set $M$.
  \item For $B_3$, start with $S_0=\varnothing$ and set
  $S_{j+1}=\{n\in N \mid A\cup \head(S_j) \vdash \body(n)\}$. At the first fixed point, return the heads. Monotonicity makes the iteration ascending, and every strict step consumes an element of the finite complement $N\setminus S_j$.
  \item $B_4(N,A)=B_2(N,A\cup m(N))$, in analogy with the observation of Makinson and van der Torre for $\out_4$~\cite{mvt}.
  \end{enumerate}
  For the throughput variants, the bases $B_1$ and $B_3$ additionally include the input $A$. For both $B_2$ and $B_4$ the throughput basis is $A\cup m(N)$. These identities avoid enumerating identity norms as done in the original proof theory. Hence, finite input $A$ suffices to keep the throughput representations finite. The following result gives the central correctness
  claim of the finite basis representation (from theory \isa{IO_Certified}):
  \begin{lstlisting}
  theorem effective_basis_correct:
    assumes "finite N"
    shows "Cn (effective_basis through mode N A) =
      effective_output through mode N A"
  \end{lstlisting}
  Here, \lstinline|effective_basis| and \lstinline|effective_output| give the basis and output
  for the selected operator, throughput setting, norm set and input, respectively.
  Assuming finite $N$ and $A$, finiteness of the basis is established separately by theorem \isa{effective_basis_finite}.

  %%%%%%%%%%%%%%%%%%%%%%%%%%%%%%%%%%%%%%%%%%%%%%%%%%%%%%%%%%%%%%%%%%%%%%%%%%%%%%%%%%%%%%%%%%%%%%%%%
  \subsection{Construction of Bases}\label{ssec:construction}
  For basic output, a disjunction of norm bodies can be entailed by the input even when no individual body is entailed by itself. Each such disjunction contributes the disjunction of the corresponding heads to $B_2$. Previous work of the author proposes extracting minimal unsatisfiable subsets (MUSes) as a computational method for finding such weakly triggered sets~\cite{steenSAT}. Theory \isa{IO_MUS} formalizes this construction. %A MUS records which input formulas and negated bodies are jointly inconsistent, whereas a basis element records what follows about the \emph{heads} of the norms involved.

%  \paragraph{Encoding and extracting a support.}
  Let $A$ and $N$ be finite. For any nonempty $M\subseteq N$, classical entailment gives
  \[
   A\vdash\bigvee_{n\in M} \body(n)
   \quad\Longleftrightarrow\quad
   A\cup\{\neg \body(n)\mid n\in M\}\text{ is unsatisfiable}.
  \]
  The satisfiability test uses only the input formulas and the negated bodies. To construct the output basis, however, the associated heads of the norms involved in the MUS are also required. Two norms $(p,x)$ and $(p,y)$, for example, both contribute the formula $\neg p$ to the SAT query but have different heads. The formalization therefore additionally records the origin of each: An input formula carries an input label of the form $\isa{InputClause}(a)$, and a negated body carries its originating norm as a label of the form $\isa{NormClause}(n)$. These labels do not influence the satisfiability test.
This also allows distinguishing a negated body from an identical formula from the input. A MUS $U$ of this set of tagged formulas can then be projected to norm clauses, yielding the weakly triggered subsets $S_U=\{n\mid\isa{NormClause}(n)\in U\}$. For consistent $A$, $S_U$ is nonempty, and its contribution to the basis is $\bigvee_{n\in S_U}\head(n)$. 

  %\paragraph{Soundness and coverage of the projection.}
  For soundness and coverage of the projection, assume that $A$ is consistent. Write $\mathcal W$ for the family of weakly triggered subsets of $N$ and $\mathcal P$ for the family of MUS projections $S_U$. It is proved that 
  \[
    \mathcal P\subseteq\mathcal W
    \qquad\text{and}\qquad
    \forall S\in\mathcal W.\ \exists T\in\mathcal P.\ T\subseteq S ,
  \]
  where norms are represented as pairs of sets of satisfying assignments.
  The first assertion (\isa{mus_supports_sound}) follows because a model of $A$ falsifying all bodies in $S_U$ would satisfy every item of $U$. For the second (\isa{mus_supports_cover}), restrict the tagged collection to the input and the norms of $S$. Weak triggering makes this finite collection unsatisfiable, so it contains a MUS whose projection is contained in $S$. If $S$ is inclusion-minimal in $\mathcal W$, soundness forces $T=S$. Thus every minimal weakly triggered subset occurs as a projection (\isa{minimal_weak_MUS_complete}), even though some projections can be non-minimal.
  \medskip
  
  For a family $F$ of weakly triggered subsets of $N$, \isa{weak_family_basis} forms one disjunction of heads for each member. The lemma \isa{weak_family_basis_correct} shows why soundness and coverage suffice: Soundness makes every such disjunction an element of $B_2$. Conversely, each disjunction in $B_2$ comes from a weakly triggered subset $S$ of $N$, and coverage guarantees the existence of a $T\subseteq S$ whose head disjunction entails that of $S$.

  If $A$ is inconsistent, an input-only MUS has an empty projection. Then every singleton \(\{n\}\) with \(n\in N\) is weakly triggered. Thus, for every weakly triggered subset \(S\) of $N$, choosing any \(n\in S\) gives a weakly triggered subset \(\{n\}\subseteq S\) of $N$. Accordingly, \isa{mus_weak_family} uses the projected weakly triggered subsets for consistent input and the singleton norm sets for inconsistent input. The following theorem covers both cases:
  \begin{lstlisting}
  theorem mus_weak_family_correct:
    assumes "finite A" "finite N"
    shows "Cn (weak_family_basis (mus_weak_family A N)) =
      Cn (B2 (translate_norms N) (translate A))"
  \end{lstlisting}
  Here \isa{translate_norms} and \isa{translate} map the norm pairs and input formulas to their satisfying assignments as a convenient semantic representation. By \isa{B2_correct}, the right-hand side is precisely $\out_2$ on those interpretations. The reconstructed basis therefore decides every basic-output membership query by classical entailment.
  %%%%%%%%%%%%%%%%%%%%%%%%%%%%%%%%%%%%%%%%%%%%%%%%%%%%%%%%%%%%%%%%%%%%%%%%%%%%%%%%%%%%%%%%%%%%%%%%%
  \subsection{Constrained and Preferred Output}\label{ssec:constrained}
  The formalization of constrained and preferred output models the reasoning process as a two-step procedure, where
  the family of alternatives $\MF(N,A,C)$ is produced first, and membership in its generated output family is tested subsequently.

  For an output operator $\out$, finite norm set $N$, input $A$, and constraints $C$, it
  is already established that $\Cn(B_i(M,A)) = \out(M,A)$ for every subset of norms $M \subseteq N$.
  Then $B_i(M,A)\cup C$ and $\out_i(M,A)\cup C$ have the same models. The theorem \isa{constrained_selection_correct} in \isa{IO_Constrained} makes use of this fact to prove the family equality
  \[
   \isa{select}\bigl(\lambda M.\,\mathrm{sat}(B(M,A)\cup C),\,N\bigr)
   = \MF(N,A,C),
  \]
  where \isa{select} is the function that takes a predicate \(P\) and a finite norm set \(N\)
  and returns all inclusion-maximal subsets of \(N\) satisfying \(P\).
  
  The proof separates the SAT test from the search. Descending from $N$ by single-norm deletions yields only feasible candidates at its accepting nodes. For every feasible $X\subseteq N$, some returned candidate contains $X$. Indeed, each infeasible superset of $X$ contains a norm outside $X$ that can be deleted. Filtering the collected candidates for inclusion-maximality therefore recovers exactly $\MF(N,A,C)$. In \isa{IO_Certified}, \isa{compute_family_correct} instantiates this argument for all four operators, with and without throughput, under the satisfiability-oracle contract.
\medskip

  In theory \isa{IO_Preferred}, \isa{preferred_sets R F} takes a relation \(R\) on alternatives and a family \(F\), and selects the \(M \in F\) that no other member strictly outranks, i.e., for which no \(K\in F\) satisfies \(K\,R\,M\) and \(\neg(M\,R\,K)\). Here, \(M\,R\,K\) means that \(M\) is at least as preferred as \(K\) with respect to $R$.
  Ties and incomparable pairs can therefore survive together. The theorem \isa{preferred_output_is_gout} identifies preferred output as an instance of general output $\mathrm{gout}$ defined in previous work~\cite{steenSAT}. As expected, indifference (i.e., all norm sets have equal preference or are pairwise incomparable) recovers constrained output. Restricting the family can only remove credulous consequences and add skeptical ones (\isa{preferred_aggregation_bounds}). For a reflexive, transitive $R$, \isa{preferred_family_nonempty} guarantees a survivor whenever $N$ is finite and $F$ is nonempty. Section~\ref{ssec:brass} gives the separate argument for the specific \emph{Brass-lifting} comparison.

  For either the maximal or the preferred family, a formula $x$ is in the credulous output when $B(M,A)\cup\{\neg x\}$ is unsatisfiable for some surviving $M$, and in the skeptical output when this holds for every surviving set. These equivalences are \isa{credulous_SAT_correct} and \isa{skeptical_SAT_correct}. The theorem \isa{preferred_basis_correct} also covers aggregations other than union and intersection by taking the deductive closure of each selected basis before aggregation. The resulting specification tells an implementation both which norm family to return and how to answer queries against it.

%%%%%%%%%%%%%%%%%%%%%%%%%%%%%%%%%%%%%%%%%%%%%%%%%%%%%%%%%%%%%%%%%%%%%%%%%%%%%%%%%%%%%%%%%%%%%%%%%
%%%%%%%%%%%%%%%%%%%%%%%%%%%%%%%%%%%%%%%%%%%%%%%%%%%%%%%%%%%%%%%%%%%%%%%%%%%%%%%%%%%%%%%%%%%%%%%%%
%%%%%%%%%%%%%%%%%%%%%%%%%%%%%%%%%%%%%%%%%%%%%%%%%%%%%%%%%%%%%%%%%%%%%%%%%%%%%%%%%%%%%%%%%%%%%%%%%
\section{Results and Findings} \label{sec:insights}
  The formalization provides additional insights for the finite-base approach not discussed in previous work.
  It also reveals three issues in the original journal article~\cite{steenSAT}, concerning MUS-based reconstruction, maximal feasible subset generation and the aggregation of output bases.
  In each case, simple
  modifications are identified. Taking the corrections into account, the adequacy of the general base construction approach is formally re-established.
  The formalization helped identify errors in the reconstruction of weakly triggered norm sets, the treatment of credulous consequences and the handling of preferences on identically formulated norms with different identifiers in earlier versions of \rio.

  %%%%%%%%%%%%%%%%%%%%%%%%%%%%%%%%%%%%%%%%%%%%%%%%%%%%%%%%%%%%%%%%%%%%%%%%%%%%%%%%%%%%%%%%%%%%%%%%%
  \subsection{Grouping of Named Norms for Constrained Output}\label{ssec:grouping}
  As discussed in Sect.~\ref{ssec:design}, norms are associated with identifiers. In the
  TPTP input format of \rio, these are the names of the annotated formulas expressing the
  norms~\cite{Sut24,nxf,steen2025tptpworldinfrastructurenonclassical} assumed to be unique.
  The most straightforward method of processing these inputs is to let every named norm
  take part in the calculation of maximal feasible sets as presented in
  the formalization overview in Sect.~\ref{ssec:constrained} above.
  
  If multiple norms (with different identifiers) share the same norm content, i.e., their head
  and body, this approach can be made more selective.
  Let $I$ be the set of identifiers in the input problem (the set of all identifiers of the named
  norms in $N$), and $e:I\to L \times L$ the function
  that maps identifiers to their conditional norm.
  For any subset $M\subseteq I$ the unconstrained output can be constructed on $e[M]$ alone, i.e.,
  on the image of $M$ under $e$. Preferences, however, are specified on the identifiers themselves.
  
  For $Q\subseteq e[I]$, define the fiber of norm set $Q$ as $r_I(Q)=\{i\in I\mid e(i)\in Q\}$. If $M$ is maximal feasible and $i\in I$ has $e(i)\in e[M]$, then adding $i$ preserves the image and hence preserves feasibility. Maximality forces $i\in M$. In particular, $r_I(e[M])=M$. Conversely, if $Q$ is maximal feasible among norm sets, then $r_I(Q)$ is maximal feasible among identifier sets. Any strictly larger set must add a new norm. An analogous argument shows that $e[M]$ is maximal whenever $M$ is. This yields mutually inverse maps on the two maximal families (theorem \isa{identified_maxfamily_image} in the formalization).

  The central recovery lemma in \isa{IO_Source_Semantics} is as follows: 
  \begin{lstlisting}[mathescape=true]
  lemma identified_maxfamily_fiber_closed:
    assumes m: "M $\in$ maxfamily
      (identified_output out encode) N A C"
    shows "norm_fiber encode N (encode ` M) = M"
  \end{lstlisting}
  where \isa{identified_output} and \isa{norm_fiber} 
  are $\out^{\mathrm{id}}$ as introduced in Sect.~\ref{ssec:design}
  and $r_I$ as defined above, respectively.
  
  The proof for preservation of preferences uses \isa{identified_maxfamily_fiber_closed} to derive that
  for any two maximal feasible sets of identifiers \(M,K\), comparing their projections gives exactly the original comparison:
\[
R\bigl(r_I(e[M]),r_I(e[K])\bigr)\;\longleftrightarrow\;R(M,K).
\]

  The central representation result is then given by:
\begin{lstlisting}[mathescape=true]
theorem identified_preferred_family_image:
  "($\lambda$M. encode ` M) `
     preferred_family R (identified_output out encode) I A C
   = preferred_family
       ($\lambda$S T. R (norm_fiber encode I S) (norm_fiber encode I T))
       out (encode ` I) A C"
\end{lstlisting}
  where \isa{I} is the set of identifiers of $N$, and \isa{encode} is $e$ from above.
   The theorem says that the two ways of computing the preferred families of norm sets agree. One can compute
   the preferred sets on identifiers using $R$ and then project each selected alternative to its set of norm pairs.
   Alternatively, compute the maximal feasible sets on norm pairs and compare them by recovering
   their identifiers and applying the original relation $R$ to those identifier sets.
  \medskip
  
  The identifier considerations are straightforward for unconstrained output in the formalization:
  The basis calculation uses $e[I]$ as the norm set instead of all (named) norms, so duplicates
  are removed. As this does not change entailment strength, there is little to prove
  (theorem \isa{backend_prepare_basis_correct} in theory \isa{IO_Backend_Engine}).
  It may, however,
  increase the performance of the basis construction in the executable refinement.
  
  %%%%%%%%%%%%%%%%%%%%%%%%%%%%%%%%%%%%%%%%%%%%%%%%%%%%%%%%%%%%%%%%%%%%%%%%%%%%%%%%%%%%%%%%%%%%%%%%
  \subsection{Compatibility of Brass-lifting}\label{ssec:brass}
  \rio\ uses a tiered norm preference specification for preference-based output, i.e.,
  a finite sequence of pairwise disjoint finite sets \(T_1,\ldots,T_k\) of norm identifiers (each set $T_i$ is
  also referred to as a \emph{tier}). In each tier, norms are equally preferred. All norms of a 
  given tier $T_i$ are strictly preferred to any norm in a later tier $T_j$, $j>i$. Norm
  identifiers not assigned to any tier are incomparable (with any other identifier).
  Lifting the preference relation to a relation on norm sets is done by 
  using Brass-style lifting~\cite{brass} as presented by Parent~\cite{parent}.
  
  For finite $N$ and nonempty $\MF(N,A,C)$, theorem \isa{preferred_family_nonempty} in \isa{IO_Preferred.thy}
  guarantees a preferred alternative when the comparison on alternatives is reflexive and transitive.
  The Brass-lifting of tiered preference relations is not covered by this in general:
  Assuming a non-empty tier specification, the Brass-lifted comparison $\succeq^*$ is given by
  \[
   M\succeq^* K
   \quad:\Longleftrightarrow\quad
   \forall j\in K\setminus M.\ \exists i\in M\setminus K.\ i\succeq j .
  \]
  where $\succeq$ is the unique (weak) preference relation on norm identifiers induced by the tier preference.
  Even though $\succeq$ is transitive, $\succeq^*$ may not be:
  Consider the tier specification $[\{a,b\},\{c\},\{d\}]$. It holds that $\{a,d\}\succeq^*\{b\}\succeq^*\{a,c\}$, yet 
  $\{a,d\} \not\succeq^* \{a,c\}$. So $\succeq^*$ is not itself a preference relation.
  
  As a consequence, a separate proof of the nonemptiness of the family of preferred alternatives
  under $\succeq^*$ is required. This is given by
  
\begin{lstlisting}[mathescape=true]  
theorem tier_preferred_family_nonempty:
  assumes ne: "maxfamily out N A C $\neq$ {}"
  shows "preferred_family (tier_preference ts) out N A C $\neq$ {}"
\end{lstlisting}
where \isa{ts} is the tier specification and \isa{tier_preference} the Brass-lifted comparison
constructed from it.

  To see why at least one alternative survives, consider a nonempty family of maximal feasible alternatives. If the tier list is empty, every member survives. Otherwise, any alternative that strictly dominates $M$ must retain every unranked identifier in $M$, since no other identifier can compensate for its loss. The proof of \isa{tier_preferred_family_nonempty} first finds an inclusion-maximal unranked part $U$ among the alternatives. Along a chain of strictly increasing unranked parts, no ranked part can recur, since the alternatives are inclusion-maximal. There are only finitely many ranked parts, so the length of such a chain is bounded. Among the alternatives with unranked part $U$, choose $M$ with a maximal multiset of tier scores, assigning higher scores to higher tiers. If $K$ strictly dominates $M$, it must retain $U$, and maximality of $U$ forces its unranked part to equal $U$. The comparison thus depends only on the ranked identifiers. Since $M\not\succeq^* K$, some identifier in $K\setminus M$ outranks every identifier in $M\setminus K$. After common identifiers cancel, this gives $K$ a strictly greater multiset of scores, contradicting the choice of $M$. Hence no alternative strictly dominates $M$, so $M$ survives.

  To the author's knowledge, there are no results available in the literature that characterize
  norm preference classes for which Brass-lifting always leaves an undominated member of a
  nonempty maximal feasible family. In fact, this guarantee is established here for preferences
  given by a finite list of finite tiers, even when infinitely many norm identifiers remain unranked
  (i.e., identifiers that are not contained in any tier). Brass proves existence of a maximal
  extension for finite supernormal default theories~\cite{brass}, but this result does not directly apply
  to the context of I/O logic.

  \subsection{Clarifications to the Original Publication}\label{sec:corrections}
  %The formalization uncovered three issues
  % in the original
  %published account~\cite{steenSAT}. 
  %All of them can be fixed in a straightforward manner.
  %The issues and their corrections are discussed below.
  
  %%%%%%%%%%%%%%%%%%%%%%%%%%%%%%%%%%%%%%%%%%%%%%%%%%%%%%%%%%%%%%%%%%%%%%%%%%%%%%%%%%%%%%%%%%%%%%%%%
    \subsubsection{Weakly triggered norm sets extracted from MUSes}
    Lemma~3.10 of the article~\cite{steenSAT} relates weakly
    triggered subsets of norms to MUSes of the input together with the negated norm bodies. It is given by:
    
    \begin{extlemma}[{\cite[Lemma 3.10]{steenSAT}}]
    Let \(N^\prime\subseteq N\) be a subset of norms, \(A\) some input, and let \(D=A\cup\overline{\mathsf{body}(N)}\). It holds that
      \begin{enumerate}
      \item If \(A\blacktriangleright\!\blacktriangleright N^\prime\) then \(A^\prime\cup\overline{\mathsf{body}(N^\prime)}\) is a MUS of \(D\) for some \(A^\prime\subseteq A\), and
      \item If \(A^\prime\subseteq A\), \(A^\prime\cup\overline{\mathsf{body}(N^\prime)}\) is a MUS of \(D\), then \(A\blacktriangleright N^\prime\).
      \end{enumerate}
    \end{extlemma} 
   where $\overline{.}$ denotes element-wise negation of a set of formulas.
   In fact, part 1 of this lemma requires $A$ to be consistent.
   Otherwise, a subset of $A$ alone constitutes a MUS,
   and there need not exist a MUS involving the negated
   bodies of $N^\prime$.
   In this case, every singleton $\{n\}$ with $n \in N$
   is minimally weakly triggered.
   Additionally, part 2 of the lemma requires $N^\prime$ to be non-empty.
   Neither observation invalidates the core statement,
   but both are important technical clarifications uncovered by the
   Isabelle/HOL formalization.
   For consistent input, the corresponding results for the
   tagged construction of Sect.~\ref{ssec:construction} are
   \isa{minimal_weak_MUS_complete} and \isa{mus_supports_sound}
   in theory \isa{IO_MUS}.
  
%%%%%%%%%%%%%%%%%%%%%%%%%%%%%%%%%%%%%%%%%%%%%%%%%%%%%%%%%%%%%%%%%%%%%%%%%%%%%%%%%%%%%%%%%%%%%%%%%
    \subsubsection{Generating $\MF$}
    Figure~2 of the article gives a procedure for generating the family of maximal feasible alternatives $\MF$. It proceeds by
    searching for feasible norm subsets of $N$ by successively
    considering subsets one element smaller for feasibility. 
    As printed, the procedure can return a feasible set that is properly contained in another feasible set found on a different search branch, although only inclusion-maximal feasible sets belong in the result. 
    This can simply be amended by
    retaining only the inclusion-maximal sets in the return statement (in fact, this is what \rio\ already implemented).
    
    While Figure~2 is provided for illustrative purposes only
    in the original article,
    the as-is version gives families containing non-maximal sets nonetheless.
    In particular, retaining non-maximal feasible sets can remove skeptical consequences.
    The correctness of a corresponding recursive enumeration procedure that retains only
    inclusion-maximal feasible sets is established by the Isabelle theorems \isa{select_correct} and \isa{constrained_selection_correct} in theory \isa{IO_Constrained}.

    %%%%%%%%%%%%%%%%%%%%%%%%%%%%%%%%%%%%%%%%%%%%%%%%%%%%%%%%%%%%%%%%%%%%%%%%%%%%%%%%%%%%%%%%%%%%%%%%%
    \subsubsection{Aggregating Consequences of Alternatives}
    Section~3.4 of the article proposes a uniform method of forming a single basis for skeptical and credulous output by aggregating the individual bases of the output generated by the respective maximal feasible alternatives.
    
    However, the argument that an aggregation operation $f$ on output theories can be applied directly to their finite bases does not hold in general: It requires a corresponding base aggregation operation $f^\prime$ satisfying
    $$\mathrm{Cn}(f^\prime(B_1,\ldots,B_n)) = f(\mathrm{Cn}(B_1),\ldots,\mathrm{Cn}(B_n)).$$ 
    In particular, $f$ must preserve deductive closedness. This is the case for skeptical output, where the disjunction is the base aggregation $f^\prime$ corresponding to output aggregation $\bigcap$, given by
    $$ f^\prime(B_1,\ldots,B_n) = \left\{\bigvee_{i=1}^{n}\bigwedge B_i\right\}.$$
    For credulous output, however, no such $f^\prime$ exists in general, and the union of deductively closed theories need not be a theory itself.
    
    The corrected approach keeps the individual output bases of the maximal feasible alternatives and tests entailment separately against each basis. It accepts a conclusion if at least one alternative entails it under credulous reasoning, or if every alternative entails it under skeptical reasoning.
    The correctness of this is certified by theorems
    \isa{credulous_SAT_correct} and \isa{skeptical_SAT_correct}
    in theory file \isa{IO_Constrained.thy}.

%%%%%%%%%%%%%%%%%%%%%%%%%%%%%%%%%%%%%%%%%%%%%%%%%%%%%%%%%%%%%%%%%%%%%%%%%%%%%%%%%%%%%%%%%%%%%%%%%
%%%%%%%%%%%%%%%%%%%%%%%%%%%%%%%%%%%%%%%%%%%%%%%%%%%%%%%%%%%%%%%%%%%%%%%%%%%%%%%%%%%%%%%%%%%%%%%%%
%%%%%%%%%%%%%%%%%%%%%%%%%%%%%%%%%%%%%%%%%%%%%%%%%%%%%%%%%%%%%%%%%%%%%%%%%%%%%%%%%%%%%%%%%%%%%%%%%
\section{Executable Refinement \extr}\label{sec:refine}
The executable export of the presented Isabelle/HOL
formalization, denoted \extr, refines the semantic operations in five steps:
\begin{itemize}
\item Propositional syntax and finite lists represent formulas and norm bases. The reference SAT procedure enumerates valuations over the atoms of its input.
\item Tagged MUS enumeration (cf.\ Sect.~\ref{ssec:construction}) constructs finite bases for weakly triggered output by enumerating subsets and checking minimality by satisfiability checks on single-item deletions.
\item Adaptive search for maximal feasible families checks for distinctness of norms: If one norm occurs under different labels,
the grouping procedure (as described in Sect.~\ref{ssec:grouping}) is used. Otherwise, the set of identifiers is used directly.
\item Preparing one basis per selected alternative reduces subsequent credulous and skeptical queries to SAT tests.
\item A verified clausal encoding allows a SAT backend to replace truth-table enumeration. In particular, \extr\
supports the use of \isasat\ as a SAT backend.
\end{itemize}

\extr\ is one Isabelle-generated Standard ML module of 799 lines. Two configurations are supported: One uses the extracted truth-table procedure for SAT queries; the other calls \isasat\ through a persistent native worker and falls back to the truth-table procedure when a query exceeds \isasat's bounds or receives an inconclusive answer. Both backends use the same exhaustive searches over candidate norm sets and tagged MUS candidates.

\paragraph{Enumerating MUSes for Basis Construction.}
For the tagged collection of Sect.~\ref{ssec:construction}, the reference enumerator \isa{exec_muses} tests each sublist of the tagged collection for unsatisfiability and tests each single-item deletion for satisfiability. Single deletions suffice because every proper subset is contained in one of them. The theorem \isa{exec_muses_correct} proves that the resulting sets are exactly the MUSes. The basis proof accepts any enumerator satisfying this specification (\isa{mus_B2_with_correct}). For the concrete enumerator, its assertion is:
\begin{lstlisting}
theorem exec_MUS_B2_correct:
  "Cn (translate (set (exec_MUS_B2 N A))) =
    out2 (translate_norms (set N)) (translate (set A))"
\end{lstlisting}
Here $N$ and $A$ are lists, and \isa{translate} interprets the returned formulas as sets of valuations. To construct a basis for \(\mathrm{out}_4(N,A)\), the engine calls the \(\mathrm{out}_2\) basis constructor on \(N\) and the augmented input \(A\cup m(N)\).  With throughput, $\out_2^+(N,A)=\out_4^+(N,A)=\Cn(A\cup m(N))$. For either mode the engine therefore returns the input formulas followed by the material implications as the output basis, without enumerating MUSes.

\paragraph{Adaptive Search for Constrained and Preferred Output.}
Direct search enumerates candidate norm identifier sets and checks the unconstrained output of their norms. Grouped search enumerates sets of distinct syntactic norms, tests feasibility and recovers the complete sets of norm identifiers before preference comparison (see Sect.~\ref{ssec:grouping} for its correctness argument). 

Both search strategies implement the selection specified in Sect.~\ref{ssec:constrained} by enumerating all subsets of the
respective set of identifiers or norm pairs, testing them for feasibility and retaining the inclusion-maximal feasible subsets.
In contrast, the recursive deletion procedure discussed in Sect.~\ref{sec:corrections} stops at the first feasible set on
each search branch and subsequently filters the collected candidates for inclusion-maximality.

The adaptive search implementation tests for distinctness of norms (\isa{distinct (map code N)}) once per construction and passes the branch choice on to basis preparation. All-distinct lists take the direct path. Unconstrained output bypasses this dispatch: Its basis constructor removes repeated syntactic body--head pairs once. The theorem \isa{backend_prepare_basis_correct} proves that the deductive closure of this basis is the unconstrained output of the original norm set for every mode and throughput setting.

The theorem \isa{adaptive_family_correct} identifies the returned alternatives with the semantic preferred family. The query theorem composes selection, basis preparation and the final membership test:
\begin{lstlisting}[escapeinside={(*@}{@*)}]
theorem adaptive_answer_correct:
  assumes sat: "formula_sat_backend query"
    and bridge: "(*@$\bigwedge$@*)M K. better M K = R (set M) (set K)"
  shows "backend_answer query some
    (backend_prepare_selected query code through mode A
      (backend_adaptive_selected_ids query better code
        through mode N A C)) p =
    (if some then denote p (*@$\in$@*) preferred_credulous R
        (id_output code through mode) (set N)
        (translate (set A)) (translate (set C))
     else denote p (*@$\in$@*) preferred_skeptical R
        (id_output code through mode) (set N)
        (translate (set A)) (translate (set C)))"
\end{lstlisting}
Here \isa{query} decides propositional satisfiability, \isa{code} maps each norm identifier to its norm, and \isa{better} compares lists of identifiers according to the relation $R$ on sets. \isa{backend_adaptive_selected_ids} selects the collection of identifiers to use (either grouped or direct),
depending on the distinctness condition explained above.

Norm identifier selection and basis preparation depend neither on the conjecture nor on the aggregation flag, so the resulting family of bases can be reused. Given this family and a conjecture $p$, \isa{backend_answer} tests whether at least one basis entails $p$ when \isa{some} is true (credulous), or whether every basis entails $p$ when it is false (skeptical). For an empty family these tests return false and true, respectively.

\paragraph{SAT backends.}
To supply clauses to a SAT solver, the engine uses a Tseitin encoding to translate its input into conjunctive normal form.
Following the usual DIMACS conventions, each variable is associated with a distinct positive integer $k$. Its positive literal is written $k$ and its negation $-k$. The resulting integer clauses are satisfiable iff the original input formulas are jointly satisfiable (\isa{dimacs_cnf_correct}). For the optional IsaSAT backend, \isa{isasat_formula_query_correct} connects a conclusive answer of the bounded solver to satisfiability of the original formula list. The theorem \isa{isasat_engine_contract} guarantees that every conclusive answer of a deterministic implementation refining the bounded \isasat\ query is correct, while the verified fallback to the reference SAT procedure ensures a total satisfiability decision procedure. The adapter falls back to the reference procedure for out-of-range inputs or inconclusive answers.

A number of optional Isabelle sessions replay IsaSAT's upstream LLVM refinement \cite{isasat} and regenerate the solver and its C header. The Isabelle/HOL theories establish correctness under the SAT contract. Running \extr\ with \isasat, however, also relies on code generation, the compilers and a handwritten ML/C interface. The artifact includes the Isabelle2026 proof and driver compatibility patches\footnote{The IsaFoL revision \isa{1475076} did not build successfully with Isabelle2026, so minor adaptations were required.}. 

%%%%%%%%%%%%%%%%%%%%%%%%%%%%%%%%%%%%%%%%%%%%%%%%%%%%%%%%%%%%%%%%%%%%%%%%%%%%%%%%%%%%%%%%%%%%%%%%%
%%%%%%%%%%%%%%%%%%%%%%%%%%%%%%%%%%%%%%%%%%%%%%%%%%%%%%%%%%%%%%%%%%%%%%%%%%%%%%%%%%%%%%%%%%%%%%%%%
%%%%%%%%%%%%%%%%%%%%%%%%%%%%%%%%%%%%%%%%%%%%%%%%%%%%%%%%%%%%%%%%%%%%%%%%%%%%%%%%%%%%%%%%%%%%%%%%%
\section{A Structured Benchmark Collection}\label{sec:bench}
A collection of 1,836 benchmark problems across five families for propositional I/O reasoning systems is presented. It serves as an empirical data set both for testing the correctness of an implementation and for comparing performance across different reasoning systems. 
The collection covers membership queries for $\out_1$ through $\out_4$, with and without throughput. For constrained and preferred output, it includes both credulous and skeptical queries, and records the expected family of maximal feasible or preferred alternatives by norm identifiers. This allows a system's choice of alternatives to be checked independently of its answers to individual conjectures.

Each benchmark problem is one \emph{configuration} in the collection: It specifies the norms, input, output operator and throughput setting, any constraints, priorities and aggregation, and an ordered list of conjectures. Each entry in that list is one \emph{query} asking whether the specified output contains the conjecture. The 1,836 lists have a combined size of 18,948 queries (Table~\ref{tab:suites}). Queries within one problem share the same reasoning settings, so a prover may reuse the computed basis across them.

Two families draw on hand-authored encodings of selected norms of the EU AI Act. The first uses these encodings in application scenarios, and the second varies priorities in three of those scenarios to test how they affect preferred output. The other three families use synthetic problems. The first synthetic family enumerates all four subsets of two fixed norms, $(\top,p)$ and $(q,\neg p)$, and varies the input, constraints and priorities for each subset. A scaling suite varies the size of recurring norm patterns. A third suite with overlapping conflicts and partial priorities varies the number of conjectures per problem to test basis reuse.

The concrete benchmark problems are generated by a Python script. The script and the resulting benchmark set are available
as open-source supplemental material to this article via Zenodo~\cite{artifactBenchmarks}, licensed under the MIT License.

\begin{table}[tb]
\centering
\caption{Composition of the benchmark collection. Only the first two suites use AI Act scenarios.}\label{tab:suites}
\begin{tabular}{lrr}
\toprule
\bf Suite & \bf Configurations & \bf Queries \\
\midrule
AI Act scenarios &576&1,152\\
Preferred AI Act extension &144&288\\
Two-norm enumeration and controls &888&16,128\\
Scaling constructions &180&360\\
Overlapping conflicts and partial priorities &48&1,020\\
\midrule
\bf Total &1,836&18,948\\
\botrule
\end{tabular}
\end{table}

\subsection{I/O Logic Reasoning in TPTP}
The benchmark library is primarily distributed in the TPTP NXF format for non-classical reasoning~\cite{nxf}.
NXF uses the well-established (extended) typed first-order
format TFF~\cite{DBLP:conf/lpar/SutcliffeSCB12,DBLP:conf/cade/SutcliffeK18},
but allows additional
non-classical operators of the form {\tt \{\textit{operator\_name}\}} of variable arity,
where \texttt{\textit{operator\_name}} is either a TPTP-defined identifier (starting with {\tt \$})
or a system-defined identifier (starting with {\tt \$\$}).
They are applied using an explicit application operator {\tt @}.
\rio\ uses a particular instance of NXF for representing I/O logic reasoning problems: Norms
are represented using a dedicated {\tt \{\$\$norm\}} operator that takes two arguments (the body
and the head of the norm), and occurs in annotated formulas of role \texttt{axiom}.\footnote{
This representation is necessary as TFF tuples cannot occur at formula position.
} Inputs and conjectured outputs are standard TFF formulas of role {\tt hypothesis} and {\tt conjecture}, 
respectively, restricted to the syntactic propositional fragment.

A \emph{logic specification} is a meta-level declaration, represented by an annotated formula
of role {\tt logic}~\cite{nxf}. It specifies the exact reasoning context in which the problem
file should be interpreted. In the context of I/O logic reasoning, this includes the choice of the 
output operator, whether constrained/preferred output is to be used, which constraints are imposed
and what preferences between norms are in force (if any). The names in the preference declaration
refer to the names of the respective annotated formulas.

An example is as follows:
\begin{samepage}
\begin{lstlisting}
tff(sem, logic, $$iol == [ $$operator == $$out1,
                           $$throughput == $false,
                           $$constrained == $$credulous,
                           $$constraints == [],
                           $$preference == [[law],[policy]] ]).
                           
tff(law,    axiom, {$$norm} @ (risk,suspend)).
tff(policy, axiom, {$$norm} @ (demand,~suspend)).
tff(obs1,   hypothesis, risk).
tff(obs2,   hypothesis, demand).
tff(q1,     conjecture, suspend).
tff(q2,     conjecture, ~suspend).
\end{lstlisting}
\end{samepage}
Each \texttt{conjecture} is a separate membership question over that same problem. 
In the preference specification, earlier tiers outrank later ones.

For comparison with other ATP systems, the benchmark files can also be exported to equivalent
native input formats of \extr\ and \icp, where supported.

\subsection{Benchmark families}
\paragraph{AI Act application scenarios.}
The first suite comprises selected obligations from Articles 26 and 50 of the EU Artificial Intelligence Act~\cite{aiact} manually encoded as conditional norms. 
The Article~50 scenarios concern transparency and disclosure, including notice of AI interaction, emotion recognition or biometric categorisation, marking of synthetic content, and disclosure of deepfakes or AI-generated public-interest text. The Article~26(5) scenarios concern suspension and reporting when a deployer has reason to consider that a high-risk AI system presents a qualifying risk. Two further scenarios serve as synthetic controls. 

These encodings give rise to 48 scenarios, of which 24 address unconstrained output, 12 constrained output and 12 preferred output. Each scenario is evaluated under all four output operators, with throughput both off and on. Thus each unconstrained scenario yields eight benchmark problems. For constrained and preferred scenarios, configurations for both skeptical and credulous output are included.

For example, problem \isa{preferred-01-out1-plain-credulous} models a conflict between suspension and availability. Write $r$ for the deployer's reason to consider that the system presents a qualifying risk, $d$ for a demand to maintain availability, and $s$ for suspension of use. The problem statement is displayed in Listing~\ref{lst:suspension-availability}.

\begin{lstlisting}[caption={Suspension versus availability under preferred credulous output.},label={lst:suspension-availability},float=t,frame=lines]
tff(semantics, logic, $$iol == [
  $$operator == $$out1,
  $$throughput == $false,
  $$constrained == $$credulous,
  $$constraints == [],
  $$preference == [[law],[policy]]
]).

% Suspension duty derived from Article 26(5)
tff(law, axiom,
  {$$norm} @ (reason_to_consider_risk, suspend_use)).
% Hypothetical organizational policy
tff(policy, axiom,
  {$$norm} @ (availability_demand, ~(suspend_use))).

tff(input_0, hypothesis, reason_to_consider_risk).
tff(input_1, hypothesis, availability_demand).

tff(suspend, conjecture, suspend_use).
tff(continue, conjecture, ~(suspend_use)).
\end{lstlisting}

The preferred extension specializes three original scenarios concerning uncertain notification grounds, a chain of notice requirements, and a conflict about suspension.
For each of the three scenarios, both strict priority orders
between the two groups of norms and a tie are considered,
giving $3\times 3\times 4\times 2\times 2=144$ benchmark
problems across the four output operators, the two throughput
settings and the two aggregation modes.

\paragraph{Two-norm enumeration and controls.}
Fix the named norms $a=(\top,p)$ and $b=(q,\neg p)$. The generator takes each of the four subsets of $\{a,b\}$ as the norm base and chooses either $A=\varnothing$ or $A=\{q\}$. Each choice is tested with all four output operators, with throughput both off and on. This gives $4\times 2\times 8=64$ unconstrained configurations.

For constrained and preferred output, the generator also varies the constraints ($C=\varnothing$ or $C=\{\neg(p\land q)\}$), the aggregation (credulous or skeptical), and the preference tier declaration. It enumerates every ordered partition of every subset of the available identifiers as a possible preference. Each configuration tests all 16 Boolean functions on $p$ and $q$, with one query per function.

Nine additional scenarios contribute configurations targeting duplicate payloads, reasoning by cases, reusable triggering and infeasibility.
One unconstrained control test introduces a third atom and tests all 256 Boolean functions on three atoms in each of its eight configurations.

\paragraph{Scaling constructions.}
The scaling suite aims at investigating how prover performance changes as the size $n$ of input problems increases.
The size parameter $n$ counts a different feature in each construction:
\begin{enumerate}
\item \emph{Parallel obligations} ($\out_1$). The input contains all $n$ facts $p_i$, each triggering its own norm $(p_i,q_i)$.
\item \emph{Reusable chain} ($\out_3$). Starting from $p_0$, the query asks for $p_n$ after $n$ successive norms $(p_i,p_{i+1})$.
\item \emph{Uncertain trigger} ($\out_2$). The same $n$ norms as in the parallel construction receive only the disjunctive input $\bigvee_i p_i$. The query asks for $\bigvee_i q_i$.
\item \emph{Case reasoning with reuse} ($\out_4$). Each of the $n$ disjuncts $p_i$ starts a two-step chain $(p_i,q_i),(q_i,h)$ with a common head $h$. This gives $2n$ norms.
\item \emph{Independent conflicts} (constrained credulous $\out_1$). Each of $n$ atoms contributes two unconditional norms with opposite heads. The $2n$ norms yield $2^n$ maximal feasible alternatives, one choice of polarity per atom.
\item \emph{Repeated payloads} (preferred skeptical $\out_1$). There are $n$ named copies of $(\top,s)$ and one contrary norm $(\top,\neg s)$. One copy outranks the contrary identifier, which outranks every remaining copy.
\end{enumerate}
Five constructions use $n\in\{1,2,4,8,16,32,64,128,192,256\}$. For independent conflicts, where the number of alternatives grows exponentially, the ten sizes are $1,2,3,4,5,6,8,10,11,12$. At each size, three seeds control the order of the norm and input lists and the names of indexed atoms wherever these occur. The norm identifiers, priorities and expected answers are preserved. Each construction fixes its operator and aggregation. The largest case-reasoning instance contains 512 norms, and the largest independent-conflict instance requires all $2^{12}=4{,}096$ maximal alternatives. Each configuration has one entailed query and one negative control query.

\begin{figure}[tb]
\centering
\begin{tikzpicture}[vertex/.style={circle,draw,inner sep=0pt,minimum size=4.5mm},
                    font=\small]
  \foreach \panel/\offset/\leftx/\maxcount/\prefcount in
    {1/0/0/3/2,2/4.5/-0.78/6/4,3/9/-0.78/9/6}{
    \begin{scope}[xshift=\offset cm]
      \begin{scope}[xshift=\leftx cm]
        \node[vertex] (a) at (0,0.82) {$a$};
        \node[vertex] (b) at (-0.48,0) {$b$};
        \node[vertex] (c) at (0.48,0) {$c$};
        \draw (a)--(b)--(c)--(a);
        \draw[densely dashed,-{Stealth[length=1.6mm]}]
          (a.west) to[out=180,in=125,looseness=1.3] (b.north west);
      \end{scope}
      \ifnum\panel=2
        \node[vertex] (d) at (0.78,0.82) {$d$};
        \node[vertex] (e) at (0.78,0) {$e$};
        \draw (d)--(e);
      \fi
      \ifnum\panel=3
        \node[vertex] (d) at (0.78,0.82) {$d$};
        \node[vertex] (e) at (0.30,0) {$e$};
        \node[vertex] (f) at (1.26,0) {$f$};
        \draw (d)--(e)--(f)--(d);
      \fi
      \node at (0,-0.55) {\maxcount\ maximal, \prefcount\ preferred};
    \end{scope}
  }
\end{tikzpicture}
\caption{Conflict graphs and their numbers of maximal feasible and preferred alternatives. A solid undirected edge $uv$ imposes the constraint $\neg(u\land v)$. The dashed arrow from $a$ to $b$ indicates that identifier $n_a$ has higher priority than identifier $n_b$ ($n_a\succ n_b$). All others are incomparable.}
\label{fig:conflict-graphs}
\end{figure}
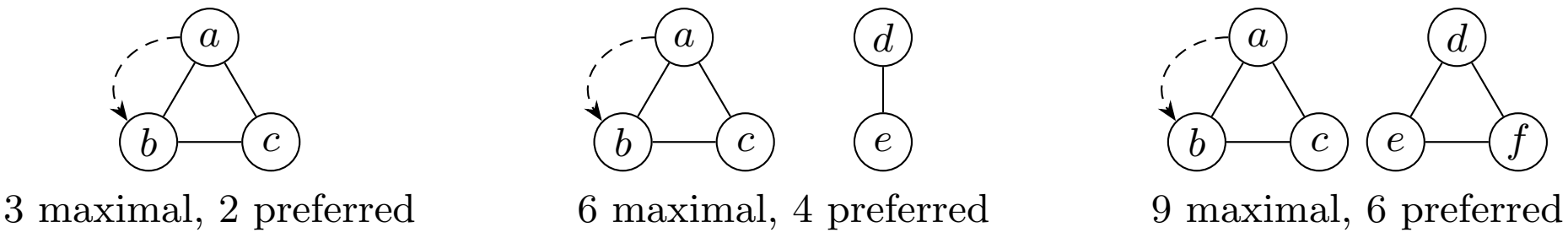

\paragraph{Overlapping conflicts.}
This family uses graphs to describe conflicts between obligations. Each vertex represents a possible obligation, and an edge joins two obligations that cannot both be imposed.
All three graphs in Fig.~\ref{fig:conflict-graphs} contain the triangle on $a,b,c$, so each of these three obligations conflicts with the other two.
The first graph consists of this triangle alone. The second adds a disjoint edge $de$, and the third adds a disjoint triangle on $d,e,f$ to the original triangle. Each vertex $v$ contributes a named norm $n_v=(\top,v)$, each edge $uv$ contributes a constraint $\neg(u\land v)$, and the input is empty. The norm associated with the last vertex ($c$, $e$ or $f$, respectively) is included twice, with the same body and head but two distinct norm identifiers. A maximal feasible alternative contains both copies whenever it selects that vertex. For each of the two smaller graphs, the conditional norm \((a,h)\) is added. Under \(\out_4\), a preferred alternative that outputs \(a\) can reuse it to derive \(h\). Under \(\out_2\), the empty input does not trigger \((a,h)\). Thus \(h\) follows credulously only under \(\out_4\). It does not follow skeptically under either operator because some preferred alternatives omit \(a\).

A maximal feasible alternative selects exactly one vertex from each component. The first triangle supplies three choices, while the rest of the graph supplies one, two or three choices, respectively. This gives $3,6,9$ maximal feasible alternatives. All three graphs use the same partial priority declaration $[\{n_a\},\{n_b\}]$. For each fixed choice outside the first triangle, the alternative selecting $a$ strictly dominates the one selecting $b$. All other identifiers are incomparable.

For each graph, both $\out_2$ and $\out_4$ are used without throughput, each with both credulous and skeptical aggregation. All settings use the same ordered list of 64 pairwise inequivalent propositional formulas. For each combination of graph, operator and aggregation, four problems are generated: The smallest asks only whether $h$ follows. The next asks about $h$, $\neg h$, $a\lor b\lor c\lor d\lor e\lor f$, and $a$. The remaining two ask the first 16 and all 64 queries, respectively. Thus each larger problem retains the earlier queries and adds new ones, while the norms, constraints, priorities and preferred family are fixed.

\subsection{Expected Answers}
For all suites except the scaling suite, the information about the expected result of each query comes from an independently implemented Python oracle. The benchmark generator Python script records the resulting families and output results provided by the oracle. Unconstrained configurations record only query answers.
The scaling suite derives its expected outcomes directly from the six constructions.

%%%%%%%%%%%%%%%%%%%%%%%%%%%%%%%%%%%%%%%%%%%%%%%%%%%%%%%%%%%%%%%%%%%%%%%%%%%%%%%%%%%%%%%%%%%%%%%%%
%%%%%%%%%%%%%%%%%%%%%%%%%%%%%%%%%%%%%%%%%%%%%%%%%%%%%%%%%%%%%%%%%%%%%%%%%%%%%%%%%%%%%%%%%%%%%%%%%
%%%%%%%%%%%%%%%%%%%%%%%%%%%%%%%%%%%%%%%%%%%%%%%%%%%%%%%%%%%%%%%%%%%%%%%%%%%%%%%%%%%%%%%%%%%%%%%%%
\section{Evaluation}\label{sec:eval}
The extracted refinement \extr\ is evaluated on the previously presented benchmark set. 
Additionally, \extr\ is compared with other available I/O reasoning systems for performance.
The primary evaluation data produced by the measurements are available as supplemental material
via Zenodo~\cite{artifactMeasurements}.

\subsection{Reasoning Systems and Measurement Setup}
For the evaluation, \extr\ is used in two different configurations:
The extracted refinement with the verified reference SAT procedure is simply referred to as \extr, and \extr\ + \isasat\ denotes the same engine but with \isasat\ as a SAT backend.
For a comparative evaluation, \rio\ 1.5~\cite{steen_2026_24571086} is employed both as a JVM application and as a native ahead-of-time compiled executable.
Also, the latest version of \icp~\cite{lellmann} is employed via SWI-Prolog.\footnote{There is no dedicated version number available. The version of \icp\ used here is based on Git revision \isa{c5a6bff}. See \url{https://github.com/blellmann/iocondprover}.} In the context of this evaluation, \icp\ is restricted to unconstrained outputs $\out_1$, $\out_1^+$, $\out_3$ and $\out_3^+$.
\icp\ also supports aggregative output (\isa{agg-out1}, \isa{agg-out3}) and consistent aggregative output (\isa{c-agg-out1}, \isa{c-agg-out3}). These operators come with a different semantics that cannot easily be matched with the constrained/preferred output considered in this work.

The evaluation experiments use an Intel Core i7-1355U under Linux, Poly/ML~5.9.2, OpenJDK~25.0.5.1 and SWI-Prolog~10.0.2. For each problem a wall-clock limit of five seconds for scaling is imposed, and 30 seconds for the other families. Both \extr\ configurations use a precompiled Poly/ML benchmark driver. Both \rio\ builds are minimally changed compared to the published version: The code includes timing outputs at startup, basis construction and query answering (this is used for the detailed breakdown of costs in Sects.~\ref{ssec:common} and \ref{ssec:reusing}). Poly/ML uses a 256\,MiB heap and both \rio\ versions a 512\,MiB heap.

Wall time runs from launch to exit of the prover process. The provers measure construction and query times internally, so the different phases may not sum up to the measured wall time exactly. For constrained and preferred output, \rio\ includes printing the families in construction time, whereas \extr\ records the selected family after construction.

\begin{tableorg}[tb]
\centering\small
\caption{Evaluation on all five suites. AIA denotes the original AI Act suite, Pref the preferred AI Act extension, Bnd the two-norm enumeration and controls, Scl the scaling suite, and Mix the overlapping conflicts. ``---'' marks 
unsupported suites for \icp.}\label{tab:full-results}
\begin{minipage}{\linewidth}
\centering
(a) Successful configurations\par\smallskip
\begin{tabular}{lrrrrrr}
\toprule
System & AIA & Pref & Bnd & Scl & Mix & Total\\
Suite size & 576 & 144 & 888 & 180 & 48 & 1,836\\
\midrule
\textsf{IsaIOL} & 576 & 144 & 888 & 96 & 48 & 1,752\\
\textsf{IsaIOL} + \textsf{IsaSAT} & 576 & 144 & 888 & 111 & 48 & 1,767\\
\rio JVM & 576 & 144 & 888 & \textbf{126} & 48 & \textbf{1,782}\\
\rio native & 576 & 144 & 888 & \textbf{126} & 48 & \textbf{1,782}\\
\textsf{IOCondProver} & 96/96 & --- & 44/44 & 42/60 & --- & 182/200\\
\botrule
\end{tabular}

\medskip
(b) Median construction plus query time per problem for solved configurations (ms)\par\smallskip
\begin{tabular}{lrrrrrr}
\toprule
System & AIA & Pref & Bnd & Scl & Mix & Average\\
\midrule
\textsf{IsaIOL} & \textbf{0.029} & \textbf{0.0515} & \textbf{0.020} & \textbf{0.027} & \textbf{1.435} & \textbf{0.3125}\\
\textsf{IsaIOL} + \textsf{IsaSAT} & 1.21 & 2.38 & 2.33 & 1.05 & 116.9 & 24.8\\
\rio JVM & 219.0 & 227.4 & 220.1 & 250.1 & 1,060 & 395.3\\
\rio native & 11.9 & 11.9 & 12 & 14.2 & 248.5 & 59.7\\
\textsf{IOCondProver} & 0.245 & --- & 0.43 & 0.94 & --- & ---\\
\botrule
\end{tabular}
\end{minipage}
\end{tableorg}

\subsection{Results on the Full Benchmark}
In the first experiment, all provers are evaluated on the complete benchmark set.
Table~\ref{tab:full-results} displays the results for the 1,836 problems per prover, except 
for \icp\ which only supports a fragment containing 200 problems. This gives 7,544 job pairs in total.
A job pair counts as successful if the system returns all expected query answers and, where applicable, the expected family of alternatives within the resource limits.
All 7,265 completed runs met this criterion, yielding 77,210 query answers. The 279 job pairs without
a result within the timeout all occurred in the scaling suite
(with 231 timeouts and 48 heap size exhaustions, the latter occuring only for \extr\ without \isasat).

All systems solved every supported configuration outside the scaling suite. Table~\ref{tab:full-results}(b) reports the median construction plus query time for each suite on configurations solved by all four systems covering every operator. For scaling, this restricts the comparison to 78 configurations. \textsf{IOCondProver} does not use a base construction approach, so it has no construction phase. Its entries give query time over its solved configurations. The final column weights the five suite medians equally. 

\noindent The main observations are as follows:
\begin{itemize}
  \item The system results agree across four different suites. Only the scaling suite
        shows success rate differences.
   \item For the scaling suite, \rio\ solves 70\% of the problems, 
         \extr\ and \extr\ + \isasat\ solve approx.\ 53\% and 62\%, respectively.
         Of the 60 problems supported by \icp, it solves 42 (approx. 70\% of its fragment).
   \item Among the four systems supporting every operator, \extr\ has the lowest median time
          to construct the bases and answer all queries in each of the five suites.
          The native build of \rio\ is considerably faster than the JVM-based version, and
          \extr\ has lower median reasoning times than \extr\ + \isasat\ on jointly solved configurations. 
\end{itemize}

\paragraph{Interpretation.}
In their present state, these four families serve primarily to test correctness rather than to evaluate success rates. Extensions of these suites could combine several duties and exceptions in one AI Act scenario, enumerate small bases with more than two norms, or use larger conflict graphs with more surviving alternatives to make the reasoning instances harder.
  
  \extr\ has a lower median construction plus query time than \extr\ + \isasat\ in each suite (on
  solved configurations). 
  The reference SAT procedure evaluates formulas directly in Poly/ML, enumerating valuations over the atoms of each SAT request. With few atoms this search can be cheap. The \isasat\ configuration translates each request to CNF and, for a nontrivial solver call, serializes the clauses, waits for the answer and extracts it. For many small problems, these overhead costs may dominate.
  In the scaling suite, \extr\ + \isasat\ solves 15 more configurations overall than \extr.
  It solves nine additional parallel-obligation and nine additional reusable-chain configurations, whereas only the reference backend solves the three independent-conflict configurations at $n=8$.
  It may be reasonable to implement a strategy that dispatches simple SAT calls to the internal engine,
  while more complex SAT problems are passed to \isasat. 

\subsection{Scaling Suite by Construction}
Table~\ref{tab:scale-limits} presents the largest size $n$ of the scaling suite successfully completed
by a reasoner for all three seeds within the timeout,
split by construction. The supplementary material
gives the outcome for each size and seed.

\begin{table}[tb]
\centering\small
\caption{Largest $n$ completed for all three seeds within five seconds per run. The five non-conflict constructions have a maximum of $n = 256$, and independent conflicts $n = 12$. A dash denotes an unsupported construction. \textsf{Isa} denotes \textsf{IsaIOL} and $\textsf{Isa}^2$ denotes \textsf{IsaIOL} + \textsf{IsaSAT}.}\label{tab:scale-limits}
\begin{tabular}{lrrrrr}
\toprule
Construction & \textsf{Isa} & $\textsf{Isa}^2$ & \rio\ JVM & \rio\ native & \textsf{IOCondProver}\\
\midrule
Parallel obligations & 16 & 128 & \textbf{256} & \textbf{256} & 8\\
Reusable chain & 8 & 64 & 64 & 64 & \textbf{256}\\
Uncertain triggers & 8 & 8 & \textbf{256} & \textbf{256} & ---\\
Cases with reuse & 2 & 2 & \textbf{8} & \textbf{8} & ---\\
Independent conflicts & \textbf{8} & 6 & 6 & 6 & ---\\
Repeated payloads & \textbf{256} & \textbf{256} & 16 & 16 & ---\\
\botrule
\end{tabular}
\end{table}

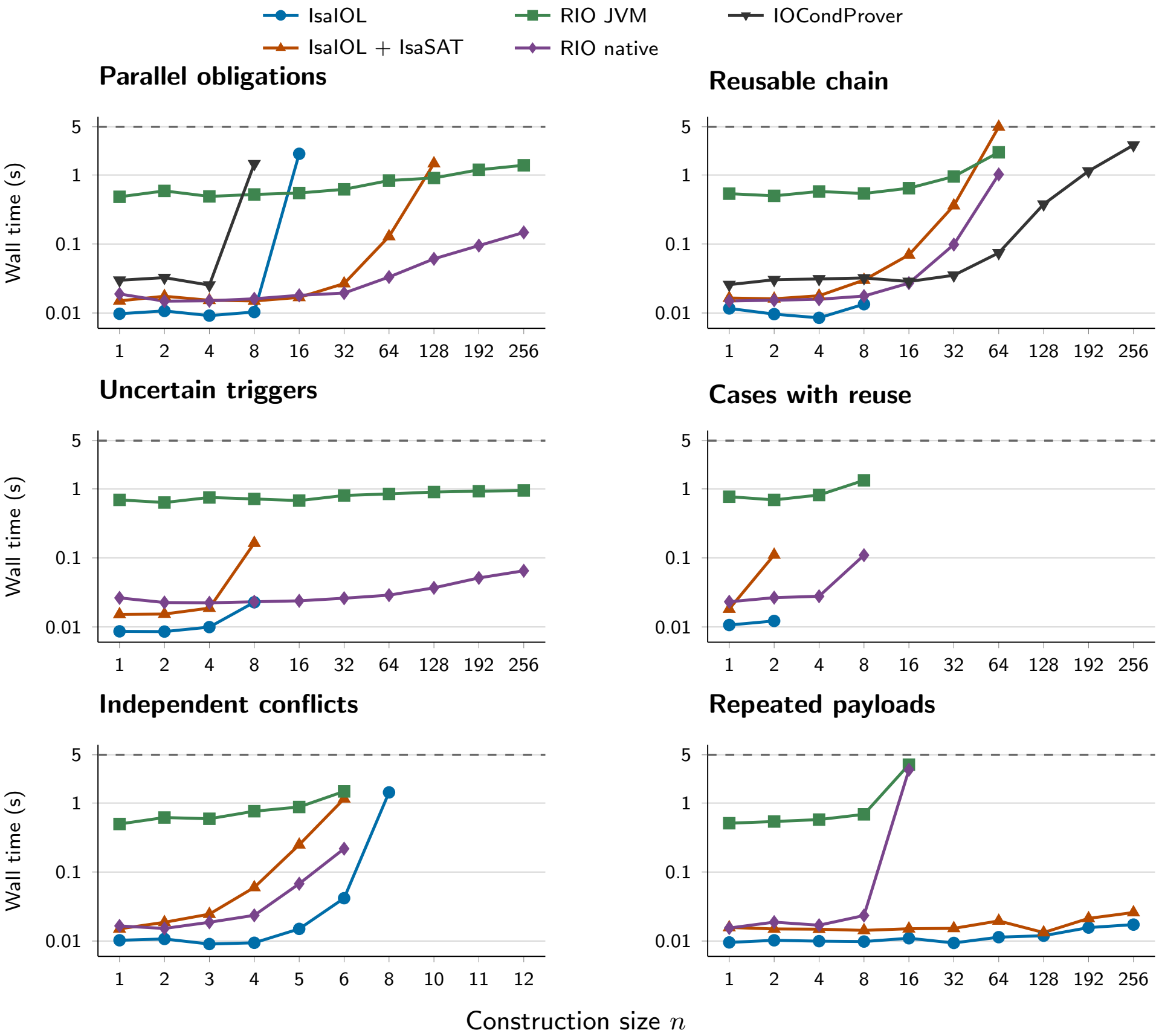
\begin{figure}[tbp]
\centering
% Figure 3. Use \input{scaling-wall-time-plot.tex} inside a figure environment.
% Preamble: \usepackage{graphicx,pgfplots,pgfplotstable}
%           \usetikzlibrary{plotmarks}
%           \pgfplotsset{compat=1.18}
% Data: ../benchmarks/results/review/coverage/scaling-by-size.csv
% Each table cell is successful_median_wall_s when all three seeds finished;
% nan denotes a size without three completed runs. Within each panel the
% tested sizes are equally spaced, in the order shown in the n column.
\begingroup
\definecolor{refblue}{HTML}{006DA8}
\definecolor{satred}{HTML}{B74A00}
\definecolor{jvmgreen}{HTML}{3E854F}
\definecolor{nativepurple}{HTML}{79448B}
\definecolor{prologgrey}{HTML}{343434}
\pgfplotsset{
  reference/.style={color=refblue,mark=*},
  isasat/.style={color=satred,mark=triangle*},
  jvm/.style={color=jvmgreen,mark=square*},
  native/.style={color=nativepurple,mark=diamond*},
  iocond/.style={color=prologgrey,mark=triangle*,mark options={rotate=180}},
}

% Parallel obligations
\pgfplotstableread{
n reference isasat jvm native iocond
1 0.009758062951732427 0.015014133008662611 0.4836090480093844 0.018894456967245787 0.02984376804670319
2 0.010723539046011865 0.017509547993540764 0.5885602670023218 0.014850375009700656 0.03258400596678257
4 0.009171524026896805 0.015299374994356185 0.489888924988918 0.015030099952127784 0.025370671995915473
8 0.010341515007894486 0.014951432007364929 0.5226114150136709 0.0160839399904944 1.4522774890065193
16 2.0300865389872342 0.016860803007148206 0.5488028000108898 0.018051322957035154 nan
32 nan 0.026728485012426972 0.6203319510095753 0.019456373003777117 nan
64 nan 0.12874813395319507 0.8323494110372849 0.033245373982936144 nan
128 nan 1.4684738999931142 0.9059316260390915 0.06099290098063648 nan
192 nan nan 1.192097418999765 0.09488384402357042 nan
256 nan nan 1.3840471020084806 0.1471995179890655 nan
}\PortfolioData

% Reusable chain
\pgfplotstableread{
n reference isasat jvm native iocond
1 0.011654180998448282 0.016493979026563466 0.5367388210142963 0.014933396014384925 0.02577400201698765
2 0.00963696901453659 0.016072041005827487 0.49946220201672986 0.015323375002481043 0.030357726966030896
4 0.008517276030033827 0.01779450901085511 0.5777407080167904 0.015830211981665343 0.03118136402918026
8 0.01342562900390476 0.030034650000743568 0.539811221009586 0.01760536601068452 0.03222484898287803
16 nan 0.06964306498412043 0.6443882570019923 0.027125760971102864 0.028624157013837248
32 nan 0.36053055996308103 0.9521884660352953 0.09818163001909852 0.03524620196549222
64 nan 4.974043399037328 2.1328771479893476 1.0202084100455977 0.07443228299962357
128 nan nan nan nan 0.3775669750175439
192 nan nan nan nan 1.140981623029802
256 nan nan nan nan 2.7169783170102164
}\ChainData

% Uncertain triggers
\pgfplotstableread{
n reference isasat jvm native
1 0.008623672998510301 0.015182813978753984 0.6932355419849046 0.026321957004256546
2 0.008549851016141474 0.01535706000868231 0.6346608620369807 0.022558010998182
4 0.009935132984537631 0.018722284003160894 0.7513115470064804 0.022335151967126876
8 0.02275746496161446 0.16401688096811995 0.7148502970230766 0.023129949986469
16 nan nan 0.6767103679594584 0.023860474990215153
32 nan nan 0.8025744759943336 0.026032341993413866
64 nan nan 0.8460459369816817 0.02883630699943751
128 nan nan 0.9008004119968973 0.03681793896248564
192 nan nan 0.9259882619953714 0.05124570400221273
256 nan nan 0.9493168040062301 0.0650815450353548
}\UncertainData

% Cases with reuse
\pgfplotstableread{
n reference isasat jvm native
1 0.01064459199551493 0.018174744967836887 0.7704774919548072 0.023132379981689155
2 0.012191732006613165 0.11051291500916705 0.6931471630232409 0.02652734098955989
4 nan nan 0.814889992994722 0.02780654502566904
8 nan nan 1.331584049970843 0.10947288799798116
16 nan nan nan nan
32 nan nan nan nan
64 nan nan nan nan
128 nan nan nan nan
192 nan nan nan nan
256 nan nan nan nan
}\CasesData

% Independent conflicts
\pgfplotstableread{
n reference isasat jvm native
1 0.010264336015097797 0.015036145050544292 0.49753226403845474 0.016581561998464167
2 0.010731723043136299 0.0187045990023762 0.6171905900118873 0.015228628006298095
3 0.009057855990249664 0.024566379957832396 0.592188766982872 0.018721778003964573
4 0.009440429043024778 0.059907436021603644 0.7618972829659469 0.023600641987286508
5 0.015018202946521342 0.24867923697456717 0.8774274080060422 0.06774802302243188
6 0.04181601997697726 1.1540959139820188 1.4760365259717219 0.21819811797467992
8 1.4276292879949324 nan nan nan
10 nan nan nan nan
11 nan nan nan nan
12 nan nan nan nan
}\ConflictsData

% Repeated payloads
\pgfplotstableread{
n reference isasat jvm native
1 0.009559799975249916 0.015743005962576717 0.5103536390233785 0.015449886966962367
2 0.010254006017930806 0.01498739595990628 0.5401512669632211 0.018804532999638468
4 0.00997062399983406 0.014865690027363598 0.5762129229842685 0.016973833029624075
8 0.00984086497919634 0.014284679957199842 0.686186537030153 0.023457893985323608
16 0.010989155969582498 0.015088015992660075 3.6049326300271787 3.0288250999874435
32 0.009392071049660444 0.015280908963177353 nan nan
64 0.011391111998818815 0.01960240100743249 nan nan
128 0.011953842011280358 0.013288736983668059 nan nan
192 0.015679915028158575 0.021312383003532887 nan nan
256 0.017317270976491272 0.02593431097920984 nan nan
}\IdentityData

% Plot one curve from an embedded table. The legend uses the same styles.
\newcommand{\iolScalingCurve}[2]{\addplot[sharp plot,#1,line width=1bp,mark size=1.6bp]
  table[x expr=\coordindex,y=#1]{#2};}
% #1 table, #2 title, #3,#4 lower-left corner in bp, #5 additional axis settings
\newcommand{\iolScalingPanel}[5]{%
  \begin{axis}[at={(#3bp,#4bp)},anchor=south west,scale only axis,
    width=151bp,height=71.4bp,xmin=-.48,xmax=9.48,
    ymode=log,ymin=.006,ymax=7,ytick={.01,.1,1,5},yticklabels={0.01,0.1,1,5},
    xtick={0,...,9},xticklabels from table={#1}{n},minor tick num=0,
    axis lines*=left,tick align=outside,major tick length=2bp,
    tick label style={font=\sffamily\fontsize{6.5}{7}\selectfont},
    title={#2},title style={at={(axis description cs:0,1)},anchor=south west,
      inner sep=0pt,yshift=3bp,font=\sffamily\bfseries\fontsize{9}{10}\selectfont},
    ylabel style={font=\sffamily\fontsize{7}{8}\selectfont},
    ymajorgrids,major grid style={black!14,line width=.45bp},
    unbounded coords=jump,filter discard warning=false,#5]
    \draw[black!60,dashed,line width=.7bp] (axis cs:-.48,5)--(axis cs:9.48,5);
    \iolScalingCurve{reference}{#1}\iolScalingCurve{isasat}{#1}\iolScalingCurve{jvm}{#1}\iolScalingCurve{native}{#1}
    \pgfplotstablegetcolsof{#1}%
    \ifnum\pgfplotsretval=6 \iolScalingCurve{iocond}{#1}\fi
  \end{axis}%
}
\newcommand{\iolScalingLegenditem}[4]{%
  \begin{scope}[shift={(#1bp,#2bp)}]
    \draw[/pgfplots/#3,line width=1bp] (0bp,0)--(12bp,0);
    \draw[/pgfplots/#3] plot[mark size=1.6bp] coordinates {(6bp,0)};
    \node[anchor=west,inner sep=0pt] at (15bp,0) {#4};
  \end{scope}}
\noindent\resizebox{\linewidth}{!}{%
\begin{tikzpicture}[font=\sffamily\fontsize{7}{8}\selectfont]
  \iolScalingLegenditem{96}{345}{reference}{IsaIOL}
  \iolScalingLegenditem{96}{334}{isasat}{IsaIOL + IsaSAT}
  \iolScalingLegenditem{181}{345}{jvm}{RIO JVM}
  \iolScalingLegenditem{181}{334}{native}{RIO native}
  \iolScalingLegenditem{253}{345}{iocond}{IOCondProver}
  \iolScalingPanel{\PortfolioData}{Parallel obligations}{40.3}{239.4}{ylabel={Wall time (s)}}
  \iolScalingPanel{\ChainData}{Reusable chain}{246.1}{239.4}{}
  \iolScalingPanel{\UncertainData}{Uncertain triggers}{40.3}{133.5}{ylabel={Wall time (s)}}
  \iolScalingPanel{\CasesData}{Cases with reuse}{246.1}{133.5}{}
  \iolScalingPanel{\ConflictsData}{Independent conflicts}{40.3}{27.5}{ylabel={Wall time (s)}}
  \iolScalingPanel{\IdentityData}{Repeated payloads}{246.1}{27.5}{}
  \node[font=\sffamily\fontsize{9}{10}\selectfont] at (201.6bp,6bp) {Construction size $n$};
  % Preserve the standalone figure's aspect ratio and margins.
  \pgfresetboundingbox
  \path[use as bounding box] (0,0) rectangle (5.6in,4.9in);
\end{tikzpicture}%
}%
\endgroup%
\caption{Wall time for the six scaling constructions. Each point gives the median wall time on a logarithmic axis for a size completed on all three seeds. The dashed line marks the time limit. \textsf{IOCondProver} supports the first two constructions.}
\label{fig:scaling-wall}
\end{figure}

Figure~\ref{fig:scaling-wall} shows how the pattern of norms affects both the time each system takes and the largest problem size it solves within the resource limits. Both \rio\ versions completed the same 126 of 180 configurations, yet \rio, \icp\ and both \extr\ configurations each reach the largest tested size on a different construction. Selected observations and interpretations are
detailed next.

\subparagraph{Reusable chains} \icp\ solves 256-link chains, whereas both \rio\ builds and \extr\ + \isasat\ reach $n = 64$. At 64 links, median wall time was 74\,ms for \icp, 1.02\,s for native \rio\ and 2.13\,s for JVM \rio. Basis construction alone accounted for 1.01\,s and 1.67\,s in the two \rio\ builds. All three runs of \extr\ + \isasat\ at this size finished close to the five-second limit (4.92--4.99\,s). \icp\ instead proves each of the two conjectures directly. Its $\out_3$ rule makes previously detached heads available when checking the next norm body \cite{lellmann}. On the positive query, detaching $p_i$ therefore supplies exactly the premise for the next link, with only one applicable unused link at each step. \icp\ becomes slower as the chain grows, taking 0.38, 1.14 and 2.72\,s at 128, 192 and 256 links, respectively.

\subparagraph{Uncertain triggers} Both \rio\ versions solve every instance up to $n=256$ (65\,ms native and 0.95\,s JVM at that size), whereas both \extr\ configurations only reach $n=8$. In this construction the input is given by $A=\{p_1\lor\cdots\lor p_n\}$ and the norms are $(p_i,q_i)$. Omitting the norm $(p_i,q_i)$ leaves a valuation in which $p_i$ is the only true input atom, so none of the remaining bodies is true. Thus the full set of norms is the unique minimal weakly triggered set, and its single head disjunction is precisely the positive query. \rio\ uses the dedicated \textsf{MUST} enumerator~\cite{bendik2020must} to obtain weakly triggered sets from MUSes. Both \extr\ versions instead enumerate subsets and test them for minimal unsatisfiability (Sect.~\ref{sec:refine}), even when only one support is required.

\subparagraph{Repeated payloads} Both \extr\ versions succeed in the configurations with 256 copies of a norm, in 17\,ms with \extr\ and 26\,ms with \extr\ + \isasat. Both \rio\ versions time out at every tested size above 16 copies. Here increasing $n$ adds identifiers but leaves just two distinct norms, the positive norm and its contrary. Grouping (see Sect.~\ref{ssec:grouping}) therefore keeps the feasibility search at four candidate payload subsets for every $n$. The cost of reading and restoring the identifiers still grows with $n$.
A separate experiment confirms the impact of grouping: With eight copies of the same norm, grouping reduces the number of SAT calls for selecting alternatives from 2,816 to just eight, independently of the SAT backend. With 128 copies, both \extr\ configurations solve all three instances within the time limit using grouping, whereas neither solves any of them without grouping.

\subparagraph{Configurations supported by all solvers} 
On the 60 scaling configurations supported by all five systems, both \rio\ builds complete 51, \extr\ + \isasat\ completes 45, \icp\ completes 42, and \extr\ completes 27. The 42 configurations solved by \icp\ comprise 30 reusable chains and 12 parallel-obligation cases, compared with 21 chains and 24 parallel-obligation cases for \extr\ + \isasat. The 24 configurations solved by all five systems have median wall times of 10.3\,ms for \extr, 16.8\,ms for \extr\ + \isasat, 15.2\,ms for native \rio, 30.4\,ms for \icp\ and 525\,ms for JVM \rio. 

\subsection{Detailed Comparison on the Common Supported Subset}\label{ssec:common}
For a closer comparison across reasoners, the full benchmark results are restricted to the 200 configurations supported by all five systems. The shared fragment comprises 96 original AI Act configurations, 44 bounded configurations and 60 scaling configurations.

Table~\ref{tab:saved-driver} gives success counts for all 200 configurations and timing medians for the 164 solved by all five systems. The difference $W-S$ is computed per problem before taking the median. Of the 1,000 job pairs, 916 completed successfully, 69 timed out and 15 ran out of memory. Both \rio\ versions solve the most configurations overall (191 each). \icp\ solves all 65 unconstrained $\out_3$ cases, including the 256-link chains. All five systems completed both throughput groups, which contain no scaling cases.

\begin{table}[tb]
\centering\small
\caption{Results for the common unconstrained fragment. Timings are median milliseconds per problem on configurations solved by all five systems. $W$ is wall time, $S$ startup, $B$ basis construction and $Q$ query answering.}\label{tab:saved-driver}
\begin{tabular}{llrrrrrr}
\toprule
Operator & System & Solved & $W$ & $S$ & $B$ & $Q$ & $W-S$\\
\midrule
$\out_1$ & \textsf{IsaIOL} & 50/65 & \textbf{9.02} & 6.55 & \textbf{0.005} & \textbf{0.001} & 2.68\\
 & \textsf{IsaIOL} + \textsf{IsaSAT} & 59/65 & 15.30 & 8.21 & 0.195 & 0.070 & 7.95\\
 & \rio\ native & \textbf{65/65} & 15.15 & \textbf{1.70} & 11.25 & 0.027 & 13.36\\
 & \textsf{IOCondProver} & 47/65 & 28.58 & 24.68 & --- & 0.304 & \textbf{2.58}\\
 & \rio\ JVM & \textbf{65/65} & 513.33 & 137.78 & 181.76 & 4.510 & 363.99\\
\midrule
$\out_1^+$ & \textsf{IsaIOL} & 35/35 & \textbf{8.78} & 5.97 & \textbf{0.005} & \textbf{0.010} & \textbf{2.66}\\
 & \textsf{IsaIOL} + \textsf{IsaSAT} & 35/35 & 15.34 & 7.74 & 0.160 & 0.130 & 7.60\\
 & \rio\ native & 35/35 & 14.87 & \textbf{1.64} & 10.93 & 0.043 & 13.24\\
 & \textsf{IOCondProver} & 35/35 & 29.35 & 24.30 & --- & 0.456 & 2.82\\
 & \rio\ JVM & 35/35 & 512.45 & 136.56 & 195.91 & 3.961 & 376.48\\
\midrule
$\out_3$ & \textsf{IsaIOL} & 47/65 & \textbf{9.12} & 5.98 & \textbf{0.013} & \textbf{0.002} & 2.67\\
 & \textsf{IsaIOL} + \textsf{IsaSAT} & 56/65 & 16.30 & 7.46 & 0.755 & 0.068 & 8.85\\
 & \rio\ native & 56/65 & 15.10 & \textbf{1.74} & 11.13 & 0.024 & 13.37\\
 & \textsf{IOCondProver} & \textbf{65/65} & 27.69 & 23.87 & --- & 0.238 & \textbf{2.49}\\
 & \rio\ JVM & 56/65 & 506.58 & 133.52 & 184.28 & 4.327 & 370.04\\
\midrule
$\out_3^+$ & \textsf{IsaIOL} & 35/35 & \textbf{8.61} & 6.17 & \textbf{0.008} & \textbf{0.010} & \textbf{2.73}\\
 & \textsf{IsaIOL} + \textsf{IsaSAT} & 35/35 & 15.98 & 6.63 & 0.422 & 0.101 & 8.61\\
 & \rio\ native & 35/35 & 15.34 & \textbf{1.69} & 11.45 & 0.043 & 13.48\\
 & \textsf{IOCondProver} & 35/35 & 28.01 & 23.89 & --- & 0.499 & 2.92\\
 & \rio\ JVM & 35/35 & 500.19 & 132.75 & 191.88 & 3.847 & 369.58\\
\botrule
\end{tabular}
\end{table}

\extr\ has the lowest median wall time in each operator group, followed by native \rio\ and \extr\ + \isasat. After subtracting startup time, \icp\ has the lowest median for $\out_1$ and $\out_3$, and \extr\ for both throughput variants.
On the 164 configurations solved by all provers, \extr\ takes less wall time than \icp\ in all cases, and \extr\ + \isasat\ does so on 163 configurations. Comparing wall time after startup ($W-S$), \extr\ still takes less time than \icp\ on 98 configurations, but \extr\ + \isasat\ does so on only 24. For construction plus query time ($B+Q$) compared with query time ($Q$) for \icp, the corresponding counts are 161 and 51. In overall wall time against native \rio, \extr\ and \extr\ + \isasat\ are faster on 160 and 62 configurations, respectively. Both are faster than JVM \rio\ on all 164.

Native \rio\ spends a median of about 11\,ms on basis construction across the four groups. \icp\ has no basis-construction phase. Its query timings include preprocessing and proving each conjecture. 

\paragraph{Interpretation.}
Both \rio\ and \extr\ test each norm once for the parallel $\out_1$ obligations and iterate for the $\out_3$ chains, where each round enables one further link. This explains why chains require more trigger tests within either system. On later rounds \rio\ tests only the remaining norms, whereas such an optimization is not included in \extr. Moreover, to detect the fixed point, \extr\ compares $S_j$ and $S_{j+1}$ modulo logical equivalence of the respective norm bodies and heads (function \isa{be_same}). On the 64-link chains in Fig.~\ref{fig:scaling-wall}, \extr\ + \isasat\ made 33,419--35,037 SAT calls per problem. Trigger tests account for only $64(2\cdot64+1)=8{,}256$ calls, since the loop condition tests all 64 norms 65 times and the loop body repeats these tests 64 times. Most SAT calls thus serve to detect the fixed point. These differences may contribute to the shorter wall times of \rio; a more
in-depth assessment is future work.

On the jointly solved configurations, \extr\ + \isasat\ often takes less wall time than \icp, but \icp\ often takes less time after startup. On 63 of the 161 configurations on which \extr\ uses less reasoning time than \icp, other costs after startup, including input loading and result handling, outweigh this advantage.

\subsection{Reusing Bases Across Conjectures} \label{ssec:reusing}
For multiple conjectures over the same configuration, the time needed to construct one basis and test all conjectures against it is compared with the time needed to prove each conjecture independently.
To that end, these strategies are tested on the chain $(r,q),(q,p)$ with input $r$, under $\out_1$ and $\out_3$ without throughput. For each operator, every system received the same prefixes of 1, 16 and 256 conjectures from a list containing one formula for every Boolean function on $p,q,r$.

Both \extr\ setups and both \rio\ builds construct the basis once. For each conjecture, \icp\ preprocesses the norms and the conjecture, and attempts an independent proof. These experiments are repeated three times with a 60-second timeout. All 90 runs in this comparison succeeded and returned the expected answers. Table~\ref{tab:ordinary-multi} separates costs for basis construction and query answering, and reports their combined reasoning time and wall clock time for each prefix
(combined reasoning time is computed per problem before taking the median).

\begin{table}[tb]
\centering\small
\caption{Median times (ms) for the query prefix on the two-norm chain. Reasoning time includes one construction and all membership tests for the basis-based systems, or preprocessing and all proof attempts for \icp. A dash denotes an inapplicable phase. Each row gives the median of three runs.}\label{tab:ordinary-multi}
\renewcommand{\arraystretch}{0.96}
\begin{tabular}{lrrrrrr}
\toprule
 & \multicolumn{3}{c}{$\out_1$} & \multicolumn{3}{c}{$\out_3$}\\
System / query count & 1 & 16 & 256 & 1 & 16 & 256\\
\midrule
\multicolumn{7}{l}{\emph{Basis construction}}\\
\textsf{IsaIOL} & \textbf{0.004} & \textbf{0.004} & \textbf{0.005} & \textbf{0.019} & \textbf{0.018} & \textbf{0.023}\\
\textsf{IsaIOL} + \textsf{IsaSAT} & 0.163 & 0.16 & 0.195 & 1.22 & 1.25 & 1.22\\
Native \rio & 13.3 & 13.2 & 14.1 & 14.2 & 14.2 & 14\\
JVM \rio & 253 & 240 & 251 & 255 & 244 & 265\\
\textsf{IOCondProver} & --- & --- & --- & --- & --- & ---\\
\midrule
\multicolumn{7}{l}{\emph{Answering all queries}}\\
\textsf{IsaIOL} & \textbf{0.001} & \textbf{0.026} & \textbf{0.454} & \textbf{0.002} & \textbf{0.043} & \textbf{2.21}\\
\textsf{IsaIOL} + \textsf{IsaSAT} & 0.032 & 3.31 & 63.9 & 0.035 & 3.55 & 66.2\\
Native \rio & 0.0134 & 0.312 & 5.62 & 0.0165 & 0.378 & 6.03\\
JVM \rio & 3.33 & 13.9 & 107 & 3.37 & 12.6 & 106\\
\textsf{IOCondProver} & 0.173 & 2.46 & 50.6 & 0.131 & 4.04 & 69.7\\
\midrule
\multicolumn{7}{l}{\emph{Reasoning time}}\\
\textsf{IsaIOL} & \textbf{0.004} & \textbf{0.03} & \textbf{0.459} & \textbf{0.021} & \textbf{0.061} & \textbf{2.23}\\
\textsf{IsaIOL} + \textsf{IsaSAT} & 0.196 & 3.48 & 64.1 & 1.26 & 4.79 & 67.4\\
Native \rio & 13.3 & 13.5 & 19.7 & 14.3 & 14.6 & 20.2\\
JVM \rio & 256 & 255 & 358 & 261 & 257 & 368\\
\textsf{IOCondProver} & 0.173 & 2.46 & 50.6 & 0.131 & 4.04 & 69.7\\
\midrule
\multicolumn{7}{l}{\emph{Wall clock time}}\\
\textsf{IsaIOL} & \textbf{11.5} & \textbf{11.4} & 45.1 & \textbf{11.1} & \textbf{14.0} & 45.3\\
\textsf{IsaIOL} + \textsf{IsaSAT} & 18.0 & 16.7 & 110.2 & 12.9 & 23.6 & 114.4\\
Native \rio & 17.7 & 18.2 & \textbf{29.5} & 18.5 & 19.4 & \textbf{30.0}\\
JVM \rio & 646.2 & 655.1 & 940.4 & 646.4 & 657.8 & 951.7\\
\textsf{IOCondProver} & 37.7 & 35.5 & 94.1 & 32.4 & 36.7 & 109.3\\
\botrule
\end{tabular}
\end{table}

Under both operators, \icp\ uses less reasoning time than native \rio\ at 1 and 16 queries, and native \rio\ uses less at 256. The same holds for \extr\ + \isasat\ under $\out_3$, with a difference of only 2.3\,ms at 256 queries. JVM \rio\ under both operators and \extr\ + \isasat\ under $\out_1$ use more reasoning time than \icp\ at all three counts. Across all three prefixes and both output operators, \extr\ uses less reasoning time than \icp.

Under $\out_3$, native \rio\ spent 14.0--14.2\,ms constructing the basis across the three prefixes and 6.03\,ms testing all 256 conjectures on the longest prefix. On that prefix, \extr\ + \isasat\ spent 1.22\,ms on construction and 66.2\,ms on membership tests. \icp\ spent 69.7\,ms preprocessing and proving the 256 conjectures independently.

Measured from launch to exit (wall clock time), native \rio\ is faster than \textsf{IOCondProver} for all three counts under both operators. For example, at 16 queries under $\out_3$, their wall times were 19.4 and 36.7\,ms, respectively, and their reasoning times were 14.6 and 4.04\,ms. At 256 queries under $\out_3$, \extr\ + \isasat\ and \icp\ took 114.4 and 109.3\,ms from launch to exit.

\paragraph{Interpretation.}
On this chain, one basis can amortize its construction cost over a sufficiently long sequence of conjectures. How quickly it does so depends on both the initial construction cost and the cost of each subsequent membership test. With the reference backend, \extr\ already uses less reasoning time than \icp\ at the first conjecture under both operators, before there is any reuse. As on the common fragment (Table~\ref{tab:saved-driver}), native \rio\ starts faster than \icp. At 16 queries under $\out_3$, median startup took 2.02\,ms versus 29.74\,ms, more than offsetting the extra reasoning time for native \rio. At 256 queries, native \rio\ also finishes before \extr\ despite spending longer on construction and querying. Under both operators, median startup is about 2\,ms for native \rio\ and 10--12\,ms for \extr. The remaining time ($W-S-B-Q$), which includes input loading, result handling and shutdown, is about 8\,ms for native \rio\ and 31--36\,ms for \extr. The separate reasoning times therefore give the more direct comparison of the two strategies.

To estimate where the reasoning times meet, let $B$ be the time to construct one basis, $q$ the mean time per membership test and $p$ the mean time per independent proof, including preprocessing. Assuming constant per-query costs and $p>q$, solving $B+kq=kp$ gives $k=B/(p-q)$. For native \rio\ under $\out_3$, the 256-query medians give $B=13.98$\,ms, $q=6.03/256$\,ms and $p=69.7/256$\,ms, or about 56 queries. Using the 16-query prefix gives about 62. The corresponding estimates from the 256- and 16-query prefixes are 80 and 98 for native \rio\ under $\out_1$, and 90 and 41 for \extr\ + \isasat\ under $\out_3$. The estimate is particularly sensitive to the prefix used for \extr\ + \isasat. The prefixes vary in composition as well as length. For instance, under $\out_3$, eight of the first 16 conjectures are entailed, compared with 64 of all 256. The results for native \rio\ show that basis construction can pay off on this chain as the number of conjectures increases. The measurements, however, do not provide sufficient evidence to establish a general break-even point.

%%%%%%%%%%%%%%%%%%%%%%%%%%%%%%%%%%%%%%%%%%%%%%%%%%%%%%%%%%%%%%%%%%%%%%%%%%%%%%%%%%%%%%%%%%%%%%%%%
%%%%%%%%%%%%%%%%%%%%%%%%%%%%%%%%%%%%%%%%%%%%%%%%%%%%%%%%%%%%%%%%%%%%%%%%%%%%%%%%%%%%%%%%%%%%%%%%%
%%%%%%%%%%%%%%%%%%%%%%%%%%%%%%%%%%%%%%%%%%%%%%%%%%%%%%%%%%%%%%%%%%%%%%%%%%%%%%%%%%%%%%%%%%%%%%%%%
\section{Summary and conclusion}
In this article, a formalization of the four propositional I/O operators and their throughput variants in Isabelle/HOL is presented. Additionally, executable refinements for unconstrained, constrained and preferred output are presented. The extracted reasoning engine, denoted \extr, is, to the author's knowledge, the first stand-alone reasoning system for I/O logic extracted from a verified construction within a proof assistant. For unconstrained output, the deductive closure of a single computed basis gives exactly the output theory. For constrained and preferred output, the engine returns the selected named alternatives and prepares a basis for each. Credulous membership then amounts to entailment by some basis and skeptical membership to entailment by every basis. The correctness proof applies to every subsequent conjecture on the same input.

The formalization exposed three technical issues of the original base construction article,
all of them fixable in a straightforward manner. These findings also helped locate implementation bugs in the 
\rio\ prover. Also, the formalization provides novel correctness arguments for grouping named norms with
identical content, and for using Brass-lifting of tiered priority specifications already used in \rio.

A new, reusable and prover-independent benchmark library for I/O logic reasoning is presented. It comprises
five benchmark families totaling 1,836 configurations and 18,948 conjecture occurrences, with expected conjecture status values and named alternatives for the constrained and preferred cases. Two benchmark families are based on hand-authored scenarios
extracted from provisions of the EU AI Act. The other three families are synthetic.

\extr\ is tested against that benchmark suite and evaluated against \rio\ and \icp. The evaluation
shows complementary strengths on the scaling constructions and the competitiveness of \extr\ on the measured workloads.

\paragraph{Further work.}
\begin{itemize}
\item \emph{Improve the \extr\ refinement.} \extr\ can be improved in several places. One possible improvement is to replace the exhaustive search for minimally triggered subsets used for $\out_2$ and $\out_4$ with a more selective enumerator.
\item \emph{Extend the benchmark set.} Currently, only the synthetic scaling benchmark subfamily provides a discriminator for the reasoning success rate of the different I/O logic reasoning systems. The other four families primarily serve as correctness tests. Hence, the benchmark suite needs to be extended with larger and more complicated reasoning configurations, involving more norms and more propositional symbols within one problem.
\end{itemize}

\backmatter
\section*{Statements and Declarations}

\bmhead{Competing interests}
The author has no relevant financial or non-financial interests
to disclose.
\bmhead{Use of AI tools}
OpenAI Codex (GPT Astra 6.2) generated the benchmark and evaluation scripts from previously constructed scenario descriptions and synthetic problem designs. Major parts of the Isabelle/HOL formalization were constructed by Codex in multiple human-AI interaction loops. Also, the manuscript's text quality was improved (spelling, grammar). The appendices~\ref{app:evaluation}
and~\ref{app:engine} were mostly generated by Codex, but tested by the author afterwards.
\bmhead{Data and code availability}
Appendix~\ref{app:data} describes the software artifact \cite{artifactSoftware} and the primary measurement data \cite{artifactMeasurements}. Appendix~\ref{app:evaluation} explains how to reproduce the evaluation. Appendix~\ref{app:engine} shows how to run the extracted engine directly.

\begin{appendices}
\section{Primary data}\label{app:data}

\subsection{Contributions}
Three supplemental contribution artifacts have been archived and are accessible via Zenodo:
\begin{itemize}
\item \isa{iol-software.tar.gz}~\cite{artifactSoftware} contains the 15 core theories of \isa{IO_Automation}, their proof audit and six Standard ML exports, and the six auxiliary \isa{IOL_IsaSAT} sessions with their build support.
\item \isa{iol-benchmarks.zip}~\cite{artifactBenchmarks} contains the standalone generator, the five expected-result manifests and pre-exported inputs. Under \isa{iol-benchmarks/data/}, each suite has an \isa{inputs/} directory with one folder per configuration. Each folder contains \isa{rio.p} (TPTP NXF) and \isa{Data.ML} (Standard ML). The 200 configurations supported by \textsf{IOCondProver} also include \isa{case.pl}.
\item \isa{iol-evaluation.tar.gz}~\cite{artifactEvaluation} contains the drivers, analysis and plotting scripts, generator modules, the five benchmark manifests, the measured engine export, and \isasat\ worker sources. It extracts to \isa{IOL/benchmarks/}. This archive suffices to generate the inputs and run the evaluation with the external tools listed in Appendix~\ref{app:evaluation}. Its \isa{README.md} gives the individual experiments and commands.
\end{itemize}

\subsection{Primary measurement data from the evaluation}
The primary measurement data underlying the evaluation section are available via Zenodo~\cite{artifactMeasurements}. Place the contents of the measurement archive in \isa{IOL/benchmarks/results/review/}. Each experiment directory contains the trial records in \isa{trials.jsonl.gz} and its design in \isa{protocol.json}. The root file \isa{builds.json} identifies the measured binaries. For the full-suite comparison and the scaling figure, \isa{coverage/trials.jsonl.gz} contains exactly one record for each of the 7,544 eligible system--configuration pairs. Each record refers to its measurement conditions in \isa{coverage/protocol.json}. The comparison on the 200 shared configurations uses 1,000 of these same records. The independent multi-query experiment is stored under \isa{shared-reuse/}.

For coverage and reuse, a trial identifies the problem, system, protocol, query count, repetition and status. Its measured invocations record elapsed seconds for startup, construction, querying and wall time, with answers and selected families on completion. Query time covers the whole list of conjecture queries.

To regenerate the full-suite and shared-fragment results and the data for the scaling figure, start in the directory containing the evaluation and measurement archives. The audit needs Python~3.11 or later and checks each trial against the supplied benchmark manifests. It writes \isa{collection.md}, \isa{coverage.csv}, \isa{shared-fragment.md} and \isa{scaling-by-size.csv} in \isa{results/review/coverage/}.
\begin{lstlisting}[aboveskip=4pt,belowskip=4pt]
review=$(mktemp -d)
tar -xzf iol-evaluation.tar.gz -C "$review"
mkdir -p "$review/IOL/benchmarks/results/review"
tar -xzf iol-measurements.tar.gz \
  -C "$review/IOL/benchmarks/results/review"
cd "$review/IOL/benchmarks"
python3 analyse_coverage.py results/review/coverage
\end{lstlisting}

\section{Running the evaluation}\label{app:evaluation}
Extract \isa{iol-evaluation.tar.gz}~\cite{artifactEvaluation} and start a Bash shell in the resulting directory containing \isa{IOL/}. The reference example needs Python~3.11 or later (standard library) and Poly/ML~5.9.2 on a POSIX system. If \isa{poly} is already on the search path, skip the first listing. On Linux with \isa{isabelle} from Isabelle2026 on the search path, the following selects the bundled 64-bit Poly/ML in this shell. This setup also applies to Appendix~\ref{app:engine}.
\begin{lstlisting}[aboveskip=4pt,belowskip=4pt]
polyhome=$(isabelle getenv -b POLYML_HOME)
platform=$(isabelle getenv -b ISABELLE_PLATFORM64)
export PATH="$polyhome/$platform:$PATH"
poly --version
\end{lstlisting}

Generate all five suites in a fresh directory and run the 16 conjectures of one unconstrained out3 workload. Keep this shell open for the remaining commands in this appendix.
\begin{lstlisting}[aboveskip=4pt,belowskip=4pt]
cd IOL/benchmarks
work=$(mktemp -d)
python3 generate.py --output "$work/data"
caseid=ordinary-chain-out3-t0-ordinary
python3 evaluate.py "$work/one" --data "$work/data" \
  --suites bounded --problem "$caseid" --timeout 30 \
  --systems reference --precompile-driver
python3 analyse.py "$work/one" --single --data "$work/data"
\end{lstlisting}
The generator reports 1,836 configurations across the five suites. The reference run reports one successful trial. Its coverage table in \isa{$work/one/REPORT.md} gives 1/1 for the reference engine.

For the five-system comparison, use x86-64 Linux with Git, GNU Make, GCC and G++, zlib development headers, Clang with LLVM IR support, sbt, JDK~25 and SWI-Prolog with the HTTP/JSON library. The build needs network access to the public Git repositories and sbt dependencies. The native-image plugin obtains GraalVM CE~25.0.1 through Coursier. IsaSAT supplies one of the two SAT backends for the extracted I/O engine. The evaluation archive includes the generated solver code (\isa{isasat_restart.ll.gz}), its matching header and the C worker sources in \isa{IOL/benchmarks/shared/worker/}. The build command below uses Clang to compile and link them into \isa{isasat-worker}. This is the entire IsaSAT setup for the evaluation. The reference backend runs directly in Poly/ML, and auditing the measurement archive requires only Python. The same helper obtains IOCondProver and builds the instrumented JVM and native executables from the published \rio\~1.5 tag (\isa{aeb5376}), adding only timing probes. Run the same workload with all five systems first.
\begin{lstlisting}[aboveskip=4pt,belowskip=4pt]
deps="$work/provers"
python3 build_provers.py "$deps"
rio="$deps/rio-v1.5"
tools=(--worker "$deps/isasat-worker" --java java
       --jar "$rio/target/scala-3.9.0/rio-1.5.0.jar"
       --native "$rio/bin/rio-native" --swipl swipl
       --iocond "$deps/iocondprover/iocondprover.pl")
python3 evaluate.py "$work/five" --precompile-driver --data "$work/data" \
  --suites bounded --problem "$caseid" --timeout 30 \
  "${tools[@]}"
python3 analyse.py "$work/five" --single --data "$work/data"
\end{lstlisting}
Expect five successful trials and 1/1 in each system column of \isa{$work/five/REPORT.md}. To repeat the full timing campaign with the same executables, run
\begin{lstlisting}[aboveskip=4pt,belowskip=4pt]
python3 reproduce.py "$work/full" --data "$work/data" \
  "${tools[@]}"
\end{lstlisting}
The default sequential schedule runs the five suites, the multi-query experiment, source grouping, the supplemental SAT-cache experiment and the analyses. The five suites alone took about 46 minutes on the evaluation host. The shared-fragment comparison is derived from the full run. Each experiment writes its report in the corresponding subdirectory of \isa{$work/full/}. Use a fresh output directory for each campaign. The stage commands and CPU settings are in \isa{IOL/benchmarks/README.md}. Appendix~\ref{app:data} gives the shorter procedure for regenerating the tables from the deposited measurements.

To repeat just the measurements for Tables~\ref{tab:full-results}--\ref{tab:saved-driver} and Fig.~\ref{fig:scaling-wall}, run the following commands. The recorded run used \isa{--timing-cpu 3} on the evaluation host. The portable invocation lets the operating system select the CPU.
\begin{lstlisting}[aboveskip=4pt,belowskip=4pt]
run="$work/replay"
python3 reproduce.py "$run" --stages small mixed scale \
  --data "$work/data" "${tools[@]}"
python3 analyse_coverage.py "$run/coverage" --data "$work/data" \
  --runs "$run/runs/small-0" "$run/runs/mixed" "$run/runs/scaling"
\end{lstlisting}

The cache experiment needs only the extracted engine and the worker built above. Its report gives the call counts, elapsed times and paired ratios for each workload and backend.
\begin{lstlisting}[aboveskip=4pt,belowskip=4pt]
python3 reproduce.py "$work/cache" --stages cache-reuse \
  --data "$work/data" --worker "$deps/isasat-worker"
\end{lstlisting}

\section{Running the extracted engine}\label{app:engine}
Extract \isa{iol-software.tar.gz}~\cite{artifactSoftware} and \isa{iol-evaluation.tar.gz}~\cite{artifactEvaluation} into the same directory and start there with Poly/ML~5.9.2 on the search path (see the setup in Appendix~\ref{app:evaluation}). The supplied Standard ML export runs directly. The example uses reference SAT and reusable output without throughput. From input $p$, the norms $(p,q)$ and $(q,r)$ detach $q$ and then $r$. Both queries use the same prepared basis. Enter these shell and ML lines together in Bash.
\begin{lstlisting}[aboveskip=4pt,belowskip=4pt]
cd IOL
poly --error-exit <<ML
use "generated/io_backend_engine.ML";
open IO_Backend_Engine;
val p = Atom "p" and q = Atom "q" and r = Atom "r";
val base = backend_prepare_basis runtime_sat false Reusable
             [(p,q),(q,r)] [p];
val answers = map (backend_answer runtime_sat true [base])
                  [r, Neg r];
ML
\end{lstlisting}
The final line of output is \isa{val answers = [true, false]: bool list}. The flag \isa{true} in \isa{backend_answer} selects existential membership over the one-element family of bases.

To run the extracted engine with the persistent IsaSAT worker from \isa{IOL/}, use the following commands on x86-64 Linux with Python~3.11 or later and Clang. They use the supplied bounded manifest and build only the worker.
\begin{lstlisting}[aboveskip=4pt,belowskip=4pt]
run=$(mktemp -d)
python3 benchmarks/build_provers.py "$run/bin" --targets worker
python3 benchmarks/evaluate.py "$run/check" --suites bounded \
  --problem ordinary-chain-out3-t0-ordinary --timeout 30 \
  --systems isasat-worker --worker "$run/bin/isasat-worker"
\end{lstlisting}
Expect one successful trial covering all 16 answers.

To check the I/O formalization and reproduce its six Standard ML exports, build \isa{IO_Automation} independently of IsaSAT. Use Isabelle2026 from the same \isa{IOL/} directory. Export into an empty directory so the comparison checks every generated file.
\begin{lstlisting}[aboveskip=4pt,belowskip=4pt]
isabelle build -D .
out=$(mktemp -d)
isabelle export -n -d . -p 2 -O "$out" \
  -x "*:code/*.ML" IO_Automation
diff -qr generated "$out"
cmp "$out/io_backend_engine.ML" \
  benchmarks/shared/runtime/generated/io_backend_engine.ML
\end{lstlisting}
The export writes six ML files. Both comparisons exit silently on a match. The second checks the engine loaded by the benchmark runner. To also check the solver-specific proofs and regenerate the LLVM solver from Isabelle, follow \isa{IOL_IsaSAT/README.md}. This optional step uses Isabelle2026 and a matching Archive of Formal Proofs installation. From \isa{IOL/}, \isa{backends/isasat/prepare.sh --verify} fetches the pinned IsaFoL and Isabelle/LLVM sources, applies the supplied compatibility patches and builds the \isa{IO_IsaSAT} session and its prerequisites. It regenerates the solver and header that the benchmark build takes as inputs.
\end{appendices}
\bibliography{references}
\end{document}